\documentclass[11pt,onecolumn,journal]{IEEEtran}
\usepackage{amsmath,amssymb,amsthm,mathrsfs,booktabs,float,enumitem,xcolor}
\usepackage{iftex}
\ifXeTeX
  \usepackage{fontspec}
  \IfFontExistsTF{TeX Gyre Termes}{\setmainfont{TeX Gyre Termes}}{\IfFontExistsTF{Liberation Serif}{\setmainfont{Liberation Serif}}{\setmainfont{Latin Modern Roman}}}
\fi
\usepackage[margin=27mm]{geometry}
\usepackage[hidelinks,bookmarksnumbered]{hyperref}
\hypersetup{pdfauthor={Chuangqiang Hu, Junjie Huang, and Guorui Ma},
pdftitle={List Decoding of Algebraic Geometry Codes via Low-Degree Projections}}
\allowdisplaybreaks[1]
\floatstyle{ruled}
\newfloat{algorithm}{htbp}{loa}
\floatname{algorithm}{Algorithm}
\setlist[enumerate,1]{label=(\roman*),ref=(\roman*),leftmargin=2.3em,itemsep=2pt,topsep=3pt}
\newtheorem{mainthm}{Theorem}
\newtheorem{theorem}{Theorem}[section]
\renewcommand{\thetheorem}{\arabic{section}.\arabic{theorem}}
\newtheorem{lemma}[theorem]{Lemma}
\newtheorem{corollary}[theorem]{Corollary}
\newtheorem{proposition}[theorem]{Proposition}
\theoremstyle{definition}
\newtheorem{definition}[theorem]{Definition}
\newtheorem{construction}[theorem]{Construction}
\newtheorem{example}[theorem]{Example}
\theoremstyle{remark}
\newtheorem{remark}[theorem]{Remark}
\newcommand{\F}{\mathbb F}
\newcommand{\Lsp}{\mathcal L}
\newcommand{\ev}{\operatorname{ev}}
\newcommand{\supp}{\operatorname{supp}}
\newcommand{\soft}{\widetilde O}
\newcommand{\rr}{\boldsymbol r}
\newcommand{\pp}{\boldsymbol p}
\newcommand{\sh}{\boldsymbol\nu}
\newcommand{\mat}[1]{\boldsymbol{#1}}
\newcommand{\rev}[1]{#1} 
\title{List Decoding of Algebraic Geometry Codes via Low-Degree Projections}
\author{Chuangqiang Hu, Junjie Huang, and Guorui Ma%
\thanks{\raggedright Chuangqiang Hu and Junjie Huang are with Sun Yat-sen University, Guangzhou 510275, China (e-mail: huchq5@mail.sysu.edu.cn; huangjj@mail2.sysu.edu.cn).}%
\thanks{\raggedright Guorui Ma is with the Shanghai Institute for Mathematics and Interdisciplinary Sciences and the Research Institute of Intelligent Complex Systems, Fudan University, Shanghai 200433, China. Corresponding author: Guorui Ma (e-mail: mgr18@tsinghua.org.cn).}}
\begin{document}
\IEEEaftertitletext{\vspace{-1.5em}}
\maketitle

\begin{abstract}
We use the full pole divisor of a separable projection of degree $\gamma$ to list decode algebraic geometry codes of length $n$. Given reduced Riemann--Roch bases and local expansions, complete decoding costs an expected $\widetilde O(s^2\ell^{\omega-1}\gamma^{\omega-1}n)$ online field operations for multiplicity $s$, degree bound $\ell$ in the message variable and matrix multiplication exponent $\omega$. Ramification and coincident images are allowed. For effective message divisors and common admissible parameters, after omitting logarithmic factors, our online cost expression is at most $(\gamma/\mu)^{\omega-1}$ times the corresponding expression for the Beelen--Neiger decoder, where $\mu$ is the least positive nongap at their chosen pole. For smooth monic plane models of genus $g$ with squarefree boundary, fixed $\gamma$, bounded finite pole multiplicities and polylogarithmic $s,\ell$, the first list costs $\widetilde O(n+g)$ operations in expectation, including preparation from the equation, evaluation points and message divisor. For each fixed $\gamma\geqslant2$ we construct positive-rate families with $g=\Theta(n)$. Near the designed Johnson radius, the first list costs $\widetilde O(n)$ operations while the Beelen--Neiger online cost expression has exponent $\omega$ at every eligible pole over extensions of polylogarithmic degree. A quadratic extension supplies the auxiliary places for this comparison. For the Bassa--Beelen--Garcia--Stichtenoth family with fixed odd $c\geqslant5$ and a specified pole, the exponents in the online upper bounds differ by $(\omega-1)/(2c-1)$.
\end{abstract}
\begin{IEEEkeywords}
Algebraic geometry codes, Guruswami--Sudan algorithm, list decoding, polynomial matrices.
\end{IEEEkeywords}
\section{Introduction}\label{sec:intro}
The Guruswami--Sudan algorithm \cite{GS} for list decoding algebraic geometry (AG) codes consists of interpolation and root finding over a function field. In 1997, Sudan \cite{Sudan} decoded low-rate Reed--Solomon codes beyond half the minimum distance by interpolating a bivariate polynomial and extracting factors $z-f(x)$ for candidate messages $f$. Shokrollahi and Wasserman \cite{SW} extended this method to AG codes. In 1999, Guruswami and Sudan enlarged the decoding radius by imposing multiplicity $s$, so that each agreement gives a zero of order at least $s$ after substitution of the message function. Olshevsky and Shokrollahi \cite{OS} accelerated interpolation by exploiting the displacement structure of the linear system. For message recovery, H{\o}holdt and R.~R.~Nielsen \cite{HN} used univariate factorization over an extension field for Hermitian codes, and Augot and Pecquet \cite{AP} used Hensel lifting over function fields. In 2009, Lee and O'Sullivan \cite{LO} used module Gr\"obner bases for interpolation on the Hermitian curve. Beelen and Brander \cite{BB} and Matsumoto, Ruano, and Geil \cite{MRG} extended module methods to broader classes of one-point codes. In 2015, J.~S.~R.~Nielsen and Beelen \cite{NB} achieved subquadratic complexity in the code length for both steps on one-point Hermitian codes at fixed interpolation parameters. Wan, Chen, and Zhang \cite{WCZ} used module basis reduction for one-point elliptic codes. For general AG codes, Beelen, Rosenkilde, and Solomatov \cite{BRS} gave a fast decoder, and Beelen and Neiger \cite{BN} improved its dependence on the interpolation parameters. Beelen and Montanucci \cite{BM} reduced the genus penalty in the decoding radius using Frobenius powers. Chase decoding uses symbol reliabilities to generate several test vectors for the algebraic decoder. For Hermitian codes, Liang, Zhao, and Chen \cite{ChaseH} combined re-encoding and module basis reduction for interpolation and recovered candidate codewords directly during root finding. For elliptic codes, Wan et al.~\cite{ChaseE} developed two Chase decoders based on K\"otter interpolation and basis reduction, respectively. Li \cite{Li} gave an interpolation algorithm for one-point codes whose cost depends on the distance to the code.

Guruswami and Sudan \cite{GSrep} proved that every AG code admits a representation of polynomial size that permits polynomial-time list decoding. We ask whether a projection of lower degree can reduce the exponent of the code length in the cost of computing the complete list. In comparing decoders, we fix the code, the received word, the interpolation multiplicity, the degree in the message variable and the decoding radius.

\subsection{Motivation and Related Work}
A rational subfield determines the number of polynomial coordinates needed both to interpolate and to recover messages. For general AG codes, Beelen, Rosenkilde, and Solomatov \cite[Algorithms~6 and~7]{BRS} choose a rational place $P_\infty$ outside the evaluation divisor and a function whose only pole is $P_\infty$. The smallest possible pole order is the least positive nongap $\mu(P_\infty)$. Each coefficient of the interpolant then has $\mu(P_\infty)$ polynomial coordinates. For multiplicity $s$ and degree bound $\ell$, the rank of the module is $(\ell+1)\mu(P_\infty)$. Beelen and Neiger \cite[Secs.~IV and~V]{BN} construct a basis of small average degree for shifted Popov reduction. We write ``BN decoder'' for their decoder with the interpolation row normalized as in Section~\ref{sec:common}. We use \lq\lq BRS decoder\rq\rq{} for the algorithm of \cite[Theorem VI.1]{BRS} with the alternative generators of \cite[Remark~IV.7]{BRS} and the interpolation rule of Appendix~\ref{app:rows}.

We retain the ordinary Guruswami--Sudan multiplicities and the corresponding radius. For one-point codes, Li \cite[Corollaries~4.4 and~5.1]{Li} gives explicit bounds for maximal semi-grid $C_{ab}$ codes and for towers satisfying condition P4 in \cite[Sec.~5]{Li}. Both constructions use complete split evaluation fibers. Under the hypotheses of those corollaries, the expected cost for fixed interpolation parameters is $\soft((e+1)n)$, where $e$ is the distance of the received word to the code. Our bound is uniform in $e$ and permits incomplete fibers.

Pellikaan \cite[Sec.~2]{Pel} used gonality to bound the minimum distance of abundant codes. In our setting, a separable projection of degree $\gamma$ gives $(\ell+1)\gamma$ polynomial coordinates even if its pole divisor has several points in its support. For a hyperelliptic function field of genus $g\geqslant2$, the hyperelliptic projection has degree two, while each unramified rational place has least positive nongap $g+1$ by Proposition~\ref{prop:cs}. Can one use the full pole divisor of a projection even when distinct evaluation places have the same image? When does this choice lower the exponent of $n$ in the decoding bound?

\subsection{Main Results}

Let $F/\F_q$ be an algebraic function field of genus $g$ with full constant field $\F_q$. Let $D$ be a sum of $n$ distinct rational places. Let $G$ be a divisor disjoint from $D$ with $0\leqslant m=\deg G<n$. Write $\mathcal C=C_{\Lsp}(D,G)$ for the evaluation code and $\mathscr L(\rr,\tau)$ for its list within distance $\tau$ of $\rr$. Let $x$ define a separable projection of degree $\gamma$ finite on $D$. We use a constant extension $K=\F_{q^\eta}$ when needed. The notation $\soft$ suppresses polylogarithmic factors in the arithmetic parameters and field size. We take $\omega>2$ to be an admissible matrix multiplication exponent.

\begin{mainthm}[Complete list decoding via a low-degree projection]\label{th:main}
Assume that $x$ and $P_0$ satisfy Definition~\ref{def:proj} and that the data of Construction~\ref{con:fixed} are supplied. Let $1\leqslant s\leqslant\ell$ and $0\leqslant\tau<n$ be integers satisfying
\begin{equation}\label{eq:test}
 (\ell+1)\bigl(s(n-\tau)-g\bigr)-m\binom{\ell+1}{2}>n\binom{s+1}{2}.
\end{equation}
For every $\rr\in\F_q^n$, Algorithm~\ref{alg:decode} returns $\mathscr L(\rr,\tau)$ and the corresponding message functions. The list has at most $\ell$ elements. The algorithm is Las Vegas and uses an expected
\begin{equation}\label{eq:online}
 \soft\bigl(s^2\ell^{\omega-1}\gamma^{\omega-1}n\bigr)
\end{equation}
online operations in $K$. The bound holds for arbitrary error patterns, ramified evaluation places and coincident projection values.
\end{mainthm}

Here $s$ and $\ell$ may grow with $n$. Under the extension-degree convention of Section~\ref{sec:tools}, \eqref{eq:online} also counts operations in $\F_q$. Theorems~\ref{th:johnson} and~\ref{th:half} give parameters near the designed Johnson radius and at half the designed distance.

For comparison, take $G\geqslant0$ and fix $(s,\ell,\tau)$ satisfying \eqref{eq:test}. Use the fixed data of Section~\ref{sec:comp}, the row normalization in Proposition~\ref{prop:common} for the BN decoder and the generators and shift in Appendix~\ref{app:rows} for the BRS decoder. Write $\mu=\mu(P_\infty)$ for the least positive nongap at the common pole of the two one-point representations, and \rev{refer to Algorithm~\ref{alg:decode} as the New decoder}. The expected online upper bounds for the same complete list, in base-field operations under Section~\ref{sec:tools}, are
\[
\begin{alignedat}{3}
 &\text{BRS decoder}
 &&\quad \soft\bigl(s\ell^\omega\mu^{\omega-1}(n+g)\bigr)
 &&\quad \text{(see~\cite{BRS})},\\[2pt]
 &\text{BN decoder}
 &&\quad \soft\bigl(s^2\ell^{\omega-1}\mu^{\omega-1}(n+g)+(\ell\mu)^\omega\bigr)
 &&\quad \text{(see~\cite{BN})},\\[2pt]
 &\text{\rev{New decoder}}
 &&\quad \soft\bigl(s^2\ell^{\omega-1}\gamma^{\omega-1}n\bigr)
 &&\quad \text{\rev{(see Theorem~\ref{th:main})}}.
\end{alignedat}
\]
With logarithmic factors omitted, the first term for the BN decoder is $s/\ell$ times the bound of Beelen, Rosenkilde, and Solomatov. For the common parameters of Proposition~\ref{prop:common}, the bound for \rev{the New decoder} is at most $(\gamma/\mu)^{\omega-1}$ times that for the BN decoder. Proposition~\ref{prop:ratio} gives all three pairwise ratios of the explicit upper bounds. These comparisons give no lower bound on decoding time.

Theorem~\ref{th:plane} includes the preparation of the data from a smooth monic plane equation with squarefree boundary, the evaluation points and the message divisor. For fixed $\gamma$, bounded finite pole multiplicities and polylogarithmic $s,\ell$, the expected cost is $\soft(n+g)$. Theorem~\ref{th:families} gives positive-rate families for each fixed $\gamma\geqslant2$ with $g=\Theta(n)$. Near the designed Johnson radius, the first list costs $\soft(n)$ operations. The online bound for the BN decoder gives $\soft(n^\omega)$ for every eligible pole over the fields in Theorem~\ref{th:families}.

On the Bassa--Beelen--Garcia--Stichtenoth (BBGS) family, Lemma~\ref{lem:bbgspole} determines $\mu(P_\star)$ exactly. Corollary~\ref{cor:bbgs} gives the resulting exponent difference for the BN decoder with pole $P_\star$. We give two proofs of the nongap formula. The second counts gaps using only the curve equation, the coordinate divisors and the genus.

The factor $\gamma^{\omega-1}$ in \eqref{eq:online} comes from representing each coefficient of the interpolant by $\gamma$ polynomials using the full pole divisor of $x$. At a ramified place the valuation of $x-x(P_i)$ determines the Jordan blocks for the local conditions. If the degree bounds admit more basis elements than there are scalar interpolation conditions, a constant linear relation suffices for interpolation. For root recovery, the leading coefficient of the interpolant bounds the precision of each root class, including classes containing multiple roots.

\subsection{Organization}
Section~\ref{sec:pre} gives the interpolation conditions and the polynomial algorithms. Section~\ref{sec:dec} proves Theorem~\ref{th:main}, describes information-set re-encoding and includes precomputation for a class of plane equations. Section~\ref{sec:comp} compares the online bounds and studies the choice of $P_\infty$. Section~\ref{sec:families} computes the relevant degrees for several families. Section~\ref{sec:end} summarizes the improvements in interpolation and message recovery and their effect on the decoding complexity. Appendix~\ref{app:radius} proves the radius guarantees and gives common decoding parameters. Appendix~\ref{app:rows} gives a counterexample to a row-selection rule and verifies the interpolation steps used for the BRS decoder.

\section{Preliminaries}\label{sec:pre}
We specify the output of the decoder and the finite-dimensional interpolation problem. Two polynomial algorithms will be used to solve the local conditions and to recover messages.

\subsection{Function Fields and AG Codes}
We fix notation for divisors and evaluation. Let $\mathbb P_F$ denote the places of $F$ and $\mathbb P_F^{(1)}$ the rational places. For $P\in\mathbb P_F$, write $v_P,t_P,\mathcal O_P,\mathfrak m_P$ for the normalized valuation, a local parameter, the valuation ring and its maximal ideal. For $B\in\operatorname{Div}(F)$ put
\[
 \Lsp(B)=\{0\}\cup\{f\in F^\times:(f)+B\geqslant0\}.
\]
We write $\Lsp_K(B)$ for the corresponding space in $F_\eta=FK$, using the conorm of $B$ for a divisor defined over $\F_q$. Constant extension gives $\Lsp_K(B)=K\otimes_{\F_q}\Lsp(B)$ \cite[Sec.~3.6]{Sti}. The subscript is omitted when the field is fixed.

\begin{definition}\label{def:code}
For $D=P_1+\cdots+P_n$ and $G$ as in Section~\ref{sec:intro}, the evaluation map and code are
\[
 \ev_D:\Lsp(G)\longrightarrow\F_q^n,\qquad
 f\longmapsto(f(P_1),\ldots,f(P_n)),\qquad
 \mathcal C=\ev_D\Lsp(G).
\]
For a received word $\rr=(r_1,\ldots,r_n)$ and Hamming distance $d_H$, the required list is
\begin{equation}\label{eq:list}
 \mathscr L(\rr,\tau)=\{\mat c\in\mathcal C:d_H(\mat c,\rr)\leqslant\tau\}.
\end{equation}
\end{definition}
The kernel $\Lsp(G-D)$ is zero since $m<n$, also after constant extension. Thus $k=\dim\Lsp(G)$ is the dimension of the code. A nonzero message vanishes at at most $m$ evaluation places, so the minimum distance $d$ of a nonzero code satisfies $d\geqslant d^*=n-m$. For the zero code only the zero word needs to be tested.

\subsection{Guruswami--Sudan Decoding}
The degree of the interpolation divisor controls the number of agreements needed to force a root. Put $N=s(n-\tau)$ and choose a divisor $A$ of degree $N-1$ disjoint from $D$.

\begin{definition}\label{def:gs}
The bounded interpolation space consists of polynomials
\begin{equation}\label{eq:coeff}
 Q(z)=\sum_{j=0}^{\ell}Q_jz^j,\qquad Q_j\in\Lsp_K(A-jG)
\end{equation}
satisfying, for $1\leqslant i\leqslant n$ and $0\leqslant b<s$,
\begin{equation}\label{eq:jet}
 v_{P_i}\left(\sum_{j=b}^{\ell}\binom jb r_i^{\,j-b}Q_j\right)\geqslant s-b.
\end{equation}
The sum is the coefficient of $(z-r_i)^b$ in the expansion of $Q$ at $r_i$.
\end{definition}

\begin{lemma}\label{lem:gs}
Inequality~\eqref{eq:test} guarantees a nonzero bounded interpolant. Every nonzero bounded interpolant has positive $z$-degree and vanishes at every $f\in\Lsp_K(G)$ agreeing with $\rr$ in at least $n-\tau$ positions.
\end{lemma}
\begin{proof}
The dimension estimate in Proposition~\ref{prop:finite} gives existence. Since $Q_j f^j\in\Lsp_K(A)$ for every $j$, we have $Q(f)\in\Lsp_K(A)$. At an agreement place, $v_{P_i}(f-r_i)\geqslant1$. For $b<s$, condition~\eqref{eq:jet} gives order at least $(s-b)+b=s$ in the $b$th term of the expansion. For $b\geqslant s$, regularity of the coefficients suffices. Thus $Q(f)$ belongs to a space of degree at most $N-1-s(n-\tau)=-1$. An interpolant constant in $z$ belongs to $\Lsp_K(A-sD)=0$.
\end{proof}

Failure of \eqref{eq:test} gives no conclusion about the list. The space in Definition~\ref{def:gs} is a finite-dimensional vector space over $K$. The local conditions alone define a polynomial relation module in Section~\ref{sec:interp}. We need only one nonzero row satisfying the coefficient bounds. The final distance tests decide which recovered messages belong to \eqref{eq:list}.

\subsection{Algorithmic Tools}\label{sec:tools}
We describe the row convention for interpolation bases and the precision convention for power series roots.

\begin{definition}\label{def:shift}
For $\pp\in K[x]^{1\times r}$ and $\sh\in\mathbb Z^r$, the shifted degree is
$\deg_{\sh}\pp=\max_i(\deg p_i+\nu_i)$, with $\deg0=-\infty$.
For a nonzero row, the pivot is the largest index attaining the maximum. A nonsingular square matrix is in $\sh$-Popov form if the pivots are on the diagonal, the pivot entries are monic, and all other entries in each pivot column have strictly smaller ordinary degree than its pivot.
\end{definition}

For rows $\mat P_i$ of a shifted Popov matrix, the predictable-degree property is
\begin{equation}\label{eq:predict}
 \deg_{\sh}\left(\sum_i a_i\mat P_i\right)
 =\max_i(\deg a_i+\deg_{\sh}\mat P_i),\qquad a_i\in K[x].
\end{equation}
Indeed, among rows attaining a finite maximum choose the largest pivot. All other terms have smaller shifted degree in that column.

\begin{definition}\label{def:module}
Let $\mat E$ have $r$ rows $\mat E_h\in K^{1\times \sigma}$ and let $\mat J$ be a Jordan matrix of order $\sigma$ with ones on the superdiagonals of its blocks. A polynomial $a$ acts on a row $\mat v$ by $\mat v a(\mat J)$. An interpolation basis is a row basis over $K[x]$ of
\begin{equation}\label{eq:relation}
 \left\{\pp\in K[x]^{1\times r}:\sum_{h=1}^r\mat E_h p_h(\mat J)=0\right\}.
\end{equation}
In standard order, blocks of one eigenvalue occur together in nonincreasing order of length. The groups occur in nonincreasing order of their numbers of blocks.
\end{definition}

The characteristic polynomial of $\mat J$ annihilates each row, so the module has rank $r$. For $\sigma\geqslant r$, Jeannerod, Neiger, Schost, and Villard (JNSV) compute its shifted Popov basis deterministically in $\soft(r^{\omega-1}\sigma)$ operations for arbitrary shifts \cite[Definitions~1.1--1.2 and Theorem~1.3]{JNSV}.

\begin{definition}\label{def:roots}
For $U\in K[[x]][z]$ and precision $h>0$, a root class with representative $c\in K[x]$ and precision $b$ is $c+x^bK[[x]]$, where $\deg c<b$ and $U(c+x^b Z)\equiv0\bmod x^h$ coefficientwise in $Z$. A root set is a family of such classes whose union contains every series $y$ satisfying $U(y)\equiv0\bmod x^h$.
\end{definition}
Suppose $U\bmod x\ne0$ and $L=\deg_z U>0$. The reduced root sets of Neiger, Rosenkilde, and Schost (NRS) have at most $L$ classes. Their algorithm uses
\begin{equation}\label{eq:nrs}
 \soft(hL)+O(hR_K(L))
\end{equation}
operations, where $R_K(L)$ bounds the cost of finding all roots in $K$ of a nonzero univariate polynomial of degree at most $L$ \cite[Definitions~2.2 and~2.6, Theorem~1.2]{NRS}. The precision $b$ can vary with the class. Multiple roots are permitted.

We count operations in $\F_q$ after conversion from $K$. Polynomial arithmetic gives a cost of $\soft(\eta)$ per operation in $K$. We assume $\eta$ is bounded by a power of the logarithm of the input parameters when omitting this factor. We use the expected Las Vegas bound $R_K(L)=\soft(L\log |K|)$ \cite[Sec.~1]{NRS}. Logarithms of the field size are included in the soft notation. For bounds in $n$ alone we assume $\log q=(\log(n+2))^{O(1)}$.

\section{List Decoding via Low-Degree Projections}\label{sec:dec}
The divisor of poles of $x$ determines the number of polynomial coordinates. At an evaluation place, the ramification index determines how a local condition splits into Jordan blocks. We use both descriptions in the proof of Theorem~\ref{th:main}.

\subsection{Projection and Auxiliary Place}\label{sec:point}
Interpolation requires a coordinate finite at every evaluation place. Root finding requires a uniformizer at a single rational place.

\begin{definition}\label{def:proj}
Let $F/\F_q(x)$ be separable of degree $\gamma$ and put $H=(x)_\infty$. Assume $\supp H\cap\supp D=\varnothing$. We work over $K$ with a rational place $P_0$ of $F_\eta$ satisfying \(P_0\notin\operatorname{supp}(G)\cup\operatorname{supp}(H)\) and \(v_{P_0}(x)=1\). The divisor \(A\) is chosen such that \(\operatorname{supp}(A)\cap
\bigl(\operatorname{supp}(D)\cup\{P_0\}\bigr)
=\varnothing\). We allow $P_0=P_i$.
\end{definition}
The function $x$ induces a map $\pi_x:\mathcal X\to\mathbb P^1$ of degree $\deg H=\gamma$ on the smooth projective curve of $F$. The minimum degree of a nonconstant map over $\F_q$ is the gonality $\operatorname{gon}_{\F_q}(\mathcal X)$. We do not require a map of minimum degree. A translation by an element of $K$ is understood in $F_\eta$.

\begin{remark}\label{rem:aux}
First look for an unramified $P_i$. The Hurwitz formula gives different degree $2g+2\gamma-2$ \cite[Sec.~3.4]{Sti}, so $n>2g+2\gamma-2$ suffices. Otherwise one may use another finite unramified rational place outside $\supp G$. Before translating the initial coordinate $x_0$ to $x=x_0-x_0(P_0)$, check that $v_{P_0}(x_0-x_0(P_0))=1$. Translation preserves $H$ and $\gamma$. Put $S_G=\sum_{P\in\supp G}\deg P$. The Hasse--Weil bound \cite[Sec.~5.2]{Sti} guarantees a suitable place over $K$ if
\begin{equation}\label{eq:aux}
 q^\eta+1-2gq^{\eta/2}>2g+3\gamma-2+S_G,
\end{equation}
since poles and $\supp G$ exclude at most $\gamma+S_G$ further geometric places. For effective $G$ one has $S_G\leqslant m$. For general $G$ the degree alone need not bound $S_G$. One can meet \eqref{eq:aux} with $\eta=O(1+\log_q(g+\gamma+S_G+2))$ by taking $q^{\eta/2}>4(g+\gamma+S_G+2)$. The search belongs to precomputation.
\end{remark}

\subsection{Polynomial Representation and Basis Reduction}\label{sec:basis}
The reduced bases of Hess \cite[Theorem~5.1 and Algorithm~6.1]{Hess} give simultaneous bases for all translates by the pole divisor. Darkaoui and Weimann \cite[Proposition~5.3]{DW} state the formula for every integral translate. We give a short proof in terms of the filtration by $H$. Proposition~\ref{prop:reuse} applies the formula to the coefficient spaces as the radius varies.

\begin{lemma}\label{lem:split}
For any divisor $B$ of $F_\eta$, the $K[x]$-module
$\mathcal R(B)=\bigcup_{v\in\mathbb Z}\Lsp_K(B+vH)$
has a basis $y_0,\ldots,y_{\gamma-1}$ and integer shifts $\nu_0,\ldots,\nu_{\gamma-1}$ such that, for all $v\in\mathbb Z$,
\begin{equation}\label{eq:strings}
 \Lsp_K(B+vH)=\bigoplus_{u=0}^{\gamma-1} K[x]_{\leqslant v-\nu_u}y_u,
 \qquad \deg B+\gamma\nu_u\geqslant0.
\end{equation}
A negative upper bound denotes the zero space. We call a basis satisfying \eqref{eq:strings} reduced.
\end{lemma}
\begin{proof}
Put $V_v=\Lsp_K(B+vH)$ and $E_v=V_v/V_{v-1}$. Multiplication by $x$ induces an injection $E_v\to E_{v+1}$. Indeed, if $f\in V_v$ and $xf\in V_v$, then the inequalities at each pole of $x$ give the defining inequalities for $V_{v-1}$. Away from the poles no inequality changes.

For $v$ sufficiently negative $V_v=0$. For $v$ sufficiently large, Riemann--Roch gives $\dim E_v=\gamma$. At level $v$, lift to $V_v$ a basis of a complement of $xE_{v-1}$ in $E_v$, assigning shift $v$ to each lift. The number of lifts is $\sum_v(\dim E_v-\dim E_{v-1})=\gamma$. Induction on $v$ shows that the classes of $x^{v-\nu_u}y_u$ with $\nu_u\leqslant v$ form a basis of $E_v$. Lifting through successive quotients gives \eqref{eq:strings}. Every polynomial relation occurs in some finite layer, so the lifts are free generators. The degree inequality follows from $0\ne y_u\in V_{\nu_u}$.
\end{proof}

\begin{proposition}\label{prop:reuse}
For $0\leqslant\rho<\gamma$, fix a divisor $A_\rho$ of degree $\rho$ avoiding $D$ and $P_0$, with $A_0=0$. Write uniquely
\begin{equation}\label{eq:div}
 N-1=t\gamma+\rho,\qquad 0\leqslant\rho<\gamma,\qquad A=tH+A_\rho .
\end{equation}
For each $0\leqslant j\leqslant\ell$, a reduced basis $y_{j,u}^{(\rho)}$ with shifts $\nu_{j,u}^{(\rho)}$ for $\mathcal R(A_\rho-jG)$ gives
\begin{equation}\label{eq:reuse}
 \Lsp_K(A-jG)=
 \bigoplus_{u=0}^{\gamma-1}K[x]_{\leqslant t-\nu_{j,u}^{(\rho)}} y_{j,u}^{(\rho)} .
\end{equation}
All radii with the same residue $\rho$ use the same bases at fixed $\ell$.
\end{proposition}
\begin{proof}
Start with $\rho P_0$ and add a principal divisor whose valuations cancel the coefficients on $\supp D\cup\{P_0\}$. Weak approximation gives the prescribed valuations \cite[Sec.~1.3]{Sti}. The resulting $A_\rho$ need not be effective. Translating $v$ by $t$ in the union defining $\mathcal R$ gives $\mathcal R(A-jG)=\mathcal R(A_\rho-jG)$. Apply Lemma~\ref{lem:split} at level $t$.
\end{proof}

By \eqref{eq:reuse} and \eqref{eq:strings}, the polynomial $p_{j,u}$ multiplying $y_{j,u}^{(\rho)}$ satisfies
\[
 \deg p_{j,u}\leqslant t-\nu_{j,u}^{(\rho)}
 \leqslant (N-1-jm)/\gamma .
\]
If $\nu_{j,u}^{(\rho)}>t$, then $p_{j,u}=0$. Using $tH$ in place of $A$ would reduce the dimension lower bound in Proposition~\ref{prop:finite} by $(\ell+1)\rho$. At most $\gamma(\ell+1)$ coefficient bases cover all residues. A new radius may require longer expansions or additional basis elements with $\nu_{j,u}^{(\rho)}\leqslant t$.

\begin{example}\label{ex:two}
For $\gamma=2$, even interpolation degrees use $tH$ and odd degrees use $tH+A_1$. Increasing $N-1$ by two increases every degree bound in the selected family by one.
\end{example}

\subsection{Interpolation via Basis Reduction}\label{sec:interp}
We now express each valuation inequality in \eqref{eq:jet} as a relation under multiplication by $x$. Write $\alpha_i=x(P_i)$, $e_i=v_{P_i}(x-\alpha_i)$ and $t_i=t_{P_i}$.

\begin{lemma}\label{lem:jordan}
For $L=s-b>0$, the elements
\begin{equation}\label{eq:jordan}
 t_i^c(x-\alpha_i)^v,\qquad 0\leqslant c<e_i,\quad v\geqslant0,\quad c+e_i v<L
\end{equation}
form a basis of $\mathcal O_{P_i}/\mathfrak m_{P_i}^L$ over $K$. Multiplication by $x$ has one Jordan block of length $\lceil(L-c)/e_i\rceil$ for each $0\leqslant c<\min(e_i,L)$, with eigenvalue $\alpha_i$.
\end{lemma}
\begin{proof}
The orders $c+e_i v$ run once through $0,\ldots,L-1$ by Euclidean division. The change of basis to powers of $t_i$ is triangular with nonzero diagonal after ordering by valuation. Multiplication by $x-\alpha_i$ advances $v$ by one and kills the last vector for each $c$. Counting the allowed $v$ gives the stated lengths, whose sum is $L$. The proof uses only valuations and includes wild ramification.
\end{proof}

\begin{example}
For $e_i=2$ and $L=5$, put $u=x-\alpha_i$. The chains $(1,u,u^2)$ and $(t_i,t_i u)$ have lengths three and two. A second place with image $\alpha_i$ contributes its own chains in a different summand.
\end{example}

\begin{construction}\label{con:matrix}
Use one row of $\mat E$ per pair $(j,u)$ in \eqref{eq:reuse} and one group of columns for each pair $(i,b)$ in \eqref{eq:jet}. Denote the coordinate row of a local function $y$ in \eqref{eq:jordan} by $[y]_{i,L}$. Define
\begin{equation}\label{eq:data}
 \mat E_{(j,u),(i,b)}=
 \begin{cases}
 \displaystyle\binom jb r_i^{\,j-b}[y_{j,u}^{(\rho)}]_{i,s-b},&j\geqslant b,\\
 0,&j<b .
 \end{cases}
\end{equation}
Here $r_i^0=1$. The matrix $\mat J$ is the direct sum of the blocks in Lemma~\ref{lem:jordan}. Put the blocks in the standard order of Definition~\ref{def:module}, applying the identical permutation to the columns of $\mat E$. Let $\sh$ be the row of shifts $\nu_{j,u}^{(\rho)}$ in coordinate order.
\end{construction}

Write $r=(\ell+1)\gamma$ and $\sigma=n\binom{s+1}{2}$. In view of \eqref{eq:reuse}, put
\[
 \mathcal I_t=\bigl\{(j,u): 0\leqslant j\leqslant\ell,\ 0\leqslant u<\gamma,\
                 \nu_{j,u}^{(\rho)}\leqslant t\bigr\},
 \qquad r_a=|\mathcal I_t|.
\]
Thus $r_a$ counts the polynomials $p_{j,u}$ that the degree bounds alone do not force to vanish. When $\nu_{j,u}^{(\rho)}=t$, the polynomial $p_{j,u}$ may be any constant before interpolation. Each pair in $\mathcal I_t$ contributes one row of $\mat E$ and $t-\nu_{j,u}^{(\rho)}+1$ scalar unknowns. The decoder requires one bounded row even when $r_a>\sigma$.

\begin{proposition}\label{prop:interp}
In \eqref{eq:relation}, keep only the rows of $\mat E$ and the entries of $\sh$ indexed by $\mathcal I_t$. If $r_a>0$, a nonzero bounded interpolant exists if and only if the shifted Popov basis of this module contains a row of shifted degree at most $t$. A single bounded row or a certificate of nonexistence can be computed in $\soft(r^{\omega-1}\sigma)$ operations.
\end{proposition}
\begin{proof}
By Lemma~\ref{lem:jordan}, multiplication by $p_{j,u}(x)$ acts on the local coordinates by right multiplication by the corresponding block of $p_{j,u}(\mat J)$. Thus \eqref{eq:relation} is equivalent to \eqref{eq:jet}. Formula~\eqref{eq:reuse} identifies bounded rows with interpolants via
\[
 Q_j=\sum_{u=0}^{\gamma-1}p_{j,u}(x)y_{j,u}^{(\rho)},\qquad
 \deg_{\sh}\pp\leqslant t .
\]
Every deleted entry is zero in every bounded row. The direct sum in \eqref{eq:reuse} preserves nonzeroness. The predictable-degree property \eqref{eq:predict} proves the basis-row criterion.

If $r_a=0$, only the zero row is possible. For $1\leqslant r_a\leqslant\sigma$, the JNSV algorithm in Section~\ref{sec:tools} costs $\soft(r_a^{\omega-1}\sigma)$.

Suppose $r_a>\sigma$. Choose any $S\subseteq\mathcal I_t$ with $|S|=\sigma+1$, and let $\mat E_S$ consist of their data rows. There is a nonzero row $\mat c\in K^{1\times(\sigma+1)}$ with $\mat c\mat E_S=0$. Extending $\mat c$ by zeros gives a row of \eqref{eq:relation} since constant polynomials act by scalar multiplication. Each selected shift is at most $t$, so the row satisfies the degree bound.

Apply \cite[Theorem~1.4]{JNSV17} to $(\mat E_S,\mat J)$ with zero shift. Since a nonzero constant relation exists, \eqref{eq:predict} guarantees a basis row of degree zero. Take this row for $\mat c$. With $\sigma+1$ rows the cost is $\soft(\sigma^\omega)$, within $\soft(r^{\omega-1}\sigma)$ since $r>\sigma$. Scanning the shifts and forming the selected rows cost $O(r\sigma)$ operations.
\end{proof}

\subsection{Root Finding and Message Recovery}\label{sec:recover}
Beelen, Rosenkilde, and Solomatov \cite[Lemmas~V.29--V.32 and Algorithm~6]{BRS} recover global messages from local roots in a one-point representation. Their algorithm uses precision $2\ell m+N$. For the bounds \eqref{eq:coeff}, the leading coefficient alone shows that precision $N$ suffices. All $Q_j$ and messages are regular at $P_0$ since $P_0$ avoids $A$ and $G$. We use $x$ as the local parameter. The same precision argument applies when $A=(N-1)P_\infty$ and $P_0\ne P_\infty$.

\begin{lemma}\label{lem:precision}
Let $Q$ be a nonzero bounded interpolant of $z$-degree $L_Q$. Every root class $c_\lambda+x^{b_\lambda}K[[x]]$ computed at precision $N$ as in Definition~\ref{def:roots} satisfies $b_\lambda\geqslant m+1$.
\end{lemma}
\begin{proof}
By Lemma~\ref{lem:gs}, $L_Q\geqslant1$. The effective divisor $(Q_{L_Q})+A-L_QG$ gives
$v_{P_0}(Q_{L_Q})\leqslant N-1-L_Qm<N$.
Put $a=\min_j v_{P_0}(Q_j)$. The bound on $v_{P_0}(Q_{L_Q})$ gives $0\leqslant a<N$, so $Q\bmod x^N$ determines $a$. We apply NRS to $x^{-a}Q$ at precision $N-a$. For each returned class, Definition~\ref{def:roots} gives a polynomial identity in $Z$ modulo $x^N$ after multiplication by $x^a$. The coefficient of $Z^{L_Q}$ is $x^{b_\lambda L_Q}Q_{L_Q}$. Hence
\begin{equation}\label{eq:precision}
 N\leqslant v_{P_0}(Q_{L_Q})+b_\lambda L_Q
 \leqslant N-1-L_Qm+b_\lambda L_Q .
\end{equation}
Thus $L_Q(b_\lambda-m)\geqslant1$. The argument requires no derivative of $Q$.
\end{proof}

For recovery we need only the first $m+1$ coefficients of the representative of each class.
\begin{proposition}\label{prop:recover}
Each class in Lemma~\ref{lem:precision} supplies at most one possible message. A single Jordan block of length $m+1$ suffices to recover the candidate from its first $m+1$ coefficients.
\end{proposition}
\begin{proof}
Let $y_u,\nu_u$ be the reduced data of Lemma~\ref{lem:split} for $G$. For each representative solve
\begin{equation}\label{eq:lift}
 \sum_{u=0}^{\gamma-1}p_u(x)y_u-c_0 c_\lambda\equiv0\pmod{x^{m+1}},
 \qquad \deg p_u\leqslant-\nu_u,\quad c_0\in K .
\end{equation}
The shift $(\nu_0,\ldots,\nu_{\gamma-1},0)$ with bound zero restricts the last polynomial coordinate to a constant. In the power basis modulo $x^{m+1}$, multiplication by $x$ is one nilpotent Jordan block. A solution with $c_0=0$ gives a function in $\Lsp_K(G-(m+1)P_0)=0$. Uniqueness in \eqref{eq:strings} forces every coordinate to vanish. Every nonzero bounded solution therefore normalizes to $c_0=1$, and two normalized solutions have zero difference.
The same row search as in Proposition~\ref{prop:interp} applies to \eqref{eq:lift} with bound zero and length $m+1$. The basis elements $y_u$ with $\nu_u\leqslant0$ are linearly independent in $\Lsp_K(G)$ by \eqref{eq:strings}. There are at most $\dim_K\Lsp_K(G)\leqslant m+1$ of them, the last inequality following from the injective expansion modulo $x^{m+1}$. The normalization coordinate adds at most one further row.
\end{proof}

A candidate reconstructed from a prefix may fail other conditions. We evaluate the candidate at $D$ and retain only vectors in $\F_q^n$ at distance at most $\tau$, removing duplicates. To see that retained messages descend, let $\varphi$ fix $F$ and act on $K$ by $a\mapsto a^q$. The divisor $G$ and the places $P_i$ are defined over $\F_q$, so $\varphi(f)\in\Lsp_K(G)$ and $\ev_D(\varphi(f))=\varphi(\ev_D f)$. Injectivity gives $\varphi(f)=f$ for each retained vector. Thus $f\in\Lsp(G)$ over $\F_q$.

\subsection{Complete Decoder and Complexity}\label{sec:cost}
We separate data common to all received words from computations depending on the symbols $r_i$.

\begin{construction}\label{con:fixed}
Fix $F,D,G,x,K,P_0$ and the parameters. Prepare the embedding of $\F_q$ in $K$, the divisor in \eqref{eq:div}, the reduced bases and shifts for $G$ and $A_\rho-jG$, and the data listed here.
\begin{enumerate}
\item For each $P_i$ store $\alpha_i,e_i$ and the coordinates of the coefficient generators in \eqref{eq:jordan} at precision $s$. Truncate each chain for $L=s-b$ and store the order of the surviving blocks.
\item At $P_0$ expand the coefficient generators modulo $x^N$ and the message generators modulo $x^{m+1}$. Store the values of the message generators on $D$.
\end{enumerate}
\end{construction}

The expansions and evaluations take
$O(\gamma(\ell+1)(ns+N)+\gamma(n+m+1))$ elements of $K$. Shortening a chain discards its final vectors since the discarded terms have order at least $L$. The block permutations can also be formed at assembly. Write $T_{\rm pre}$ for the cost of constructing the field, finding $P_0$, choosing divisors, computing bases and preparing the local data. The representation of the function field affects $T_{\rm pre}$.

\begin{algorithm}[!ht]
\caption{Complete list decoding via a low-degree projection}\label{alg:decode}
\small
\textbf{Input} \quad Construction~\ref{con:fixed}, $\rr\in\F_q^n$ and $(s,\ell,\tau)$.\\
\textbf{Output} \quad The list of pairs $(\mat c,f)$, or a failure of the parameter test.
\begin{enumerate}[label=\arabic*.,leftmargin=2em,itemsep=1pt,topsep=3pt]
\item \textbf{if} \eqref{eq:test} fails \textbf{then return} \textsc{Parameters not guaranteed}.
\item Form $\mathcal I_t=\{(j,u):0\leqslant j\leqslant\ell,\ 0\leqslant u<\gamma,\ \nu_{j,u}^{(\rho)}\leqslant t\}$ and set $r_a=|\mathcal I_t|$. In Construction~\ref{con:matrix}, compute only the rows and shifts indexed by $\mathcal I_t$ and order the blocks as in Definition~\ref{def:module}.
\item \textbf{if} $r_a\leqslant\sigma$ \textbf{then} select a shifted Popov basis row of shifted degree at most $t$.\\
\textbf{else} find a nonzero constant relation among any $\sigma+1$ rows of $\mat E$ indexed by $\mathcal I_t$.
\item Insert zeros at all unselected indices and form $Q$ by Proposition~\ref{prop:interp}.
\item Expand $Q\bmod x^N$ at $P_0$. Set $a\gets\min_j v_{P_0}(Q_j)$ and compute the NRS classes of $x^{-a}Q$ at precision $N-a$.
\item Set $\mathscr S\gets\varnothing$.
\item \textbf{for each} class $c_\lambda+x^{b_\lambda}K[[x]]$ \textbf{do}
\begin{enumerate}[label=\alph*.,leftmargin=2em,itemsep=1pt,topsep=1pt]
\item Search for a bounded row in \eqref{eq:lift} as in Proposition~\ref{prop:recover}. If none is nonzero, continue to the next class.
\item Normalize by $c_0$ to obtain $f$ and compute $\mat c\gets\ev_D f$.
\item \textbf{if} $\mat c\in\F_q^n$ and $d_H(\mat c,\rr)\leqslant\tau$ \textbf{then} $\mathscr S\gets\mathscr S\cup\{(\mat c,f)\}$.
\end{enumerate}
\item \textbf{return} $\mathscr S$.
\end{enumerate}
\end{algorithm}

\begin{proof}[Proof of Theorem~\ref{th:main}]
If \eqref{eq:test} holds, Lemma~\ref{lem:gs} gives a nonzero bounded interpolant, so $r_a>0$ by \eqref{eq:reuse}. Proposition~\ref{prop:interp} shows that either branch of the row search produces such an interpolant. Each $f$ with $\ev_D f\in\mathscr L(\rr,\tau)$ satisfies $Q(f)=0$. Its expansion lies in a returned root class. Lemma~\ref{lem:precision} and Proposition~\ref{prop:recover} recover $f$ from that class. Conversely, every retained pair belongs to the required list by the descent and distance tests in Section~\ref{sec:recover}. Distinct messages are distinct roots in the function field, so there are at most $L_Q\leqslant\ell$ of them.

The restriction of $\mat E$ in \eqref{eq:data} to $\mathcal I_t$ has $r_a\sigma\leqslant r\sigma$ entries. We compute consecutive powers of $r_i$ and only the columns $0\leqslant b<s$ of Pascal's triangle up to row $\ell$. The binomial coefficients cost $O((\ell+1)s)$ operations in any characteristic. Assembly and block ordering cost $\soft(r\sigma)$. Proposition~\ref{prop:interp} gives
\begin{equation}\label{eq:int}
 T_{\rm int}=\soft(r^{\omega-1}\sigma)
 =\soft\left((\gamma(\ell+1))^{\omega-1}n\binom{s+1}{2}\right).
\end{equation}

We next expand $Q$ modulo $x^N$ at $P_0$. By \eqref{eq:reuse}, each $p_{j,u}$ with $(j,u)\in\mathcal I_t$ has degree less than $N$ and multiplies a stored series of length $N$. Truncated products and \eqref{eq:nrs} cost
\begin{equation}\label{eq:root}
 T_{\rm root}=\soft\bigl(\gamma(\ell+1)N+L_Q N\bigr)+O(NR_K(L_Q)).
\end{equation}
Under Section~\ref{sec:tools}, the last term is $\soft(NL_Q)$ in expectation. Without suppressing field-size factors one must retain the finite-field root cost.

To recover a message from each of the at most $\ell$ root classes, we solve \eqref{eq:lift}. For each class, the row search in Proposition~\ref{prop:recover} has at most $\gamma+1$ rows and length $m+1$. Its cost is $\soft(\gamma^{\omega-1}(m+1))$. By \eqref{eq:strings} each message polynomial has degree at most $m/\gamma$. Multipoint evaluation at the distinct images and combination with the stored values at the individual places cost $\soft(\gamma n)$ per candidate. Base-field membership, distances and duplicate removal cost $\soft(\ell n)$ altogether. Hence
\begin{equation}\label{eq:rec}
 T_{\rm rec}=\soft\left(\ell\bigl(\gamma^{\omega-1}(m+1)+\gamma n\bigr)\right).
\end{equation}
Since $N\leqslant sn$, $m+1\leqslant n$, $\omega>2$ and $1\leqslant s\leqslant\ell$, the sum of \eqref{eq:int}--\eqref{eq:rec} satisfies \eqref{eq:online}. Only the finite-field root routines require random choices online. Section~\ref{sec:tools} gives the cost of field conversion.
\end{proof}

\begin{remark}
Padding the full data matrix to $r$ columns when $\sigma<r$ would give the bound $\soft(r^{\omega-1}\sigma+r^\omega)$. For $r_a>\sigma$, Jeannerod et al.~\cite[Theorem~1.4]{JNSV17} already give a full Popov basis for arbitrary shifts in
\[
 O\bigl(\sigma^\omega(\lceil r_a/\sigma\rceil+\log\sigma)\bigr)
 =\soft(r_a\sigma^{\omega-1})
\]
operations. Since $\omega>2$ and $r_a>\sigma$, we have $r_a\sigma^{\omega-1}\leqslant r_a^{\omega-1}\sigma$. Thus the full basis algorithm also gives the bound in Proposition~\ref{prop:interp}. For a single interpolant, the constant relation uses only $\sigma+1$ rows indexed by $\mathcal I_t$ and a zero shift.

The algorithm returns functions in the supplied polynomial coordinates. Conversion to an independently specified message basis is a separate linear map. The first list costs $T_{\rm pre}+T_{\rm online}$, and the preparation cost per word for $M$ words is $T_{\rm pre}/M$.
\end{remark}

\subsection{Information-Set Re-encoding}\label{sec:reenc}
An information set makes part of the interpolation constraints independent of the received word. Choose $I\leqslant D$ of degree $k$ such that $\ev_I:\Lsp(G)\to\F_q^k$ is an isomorphism. Such a set is obtained by selecting independent columns of a generator matrix. Put $f_0=\ev_I^{-1}(\rr|_I)$ and $\rr'=\rr-\ev_D f_0$.

\begin{proposition}\label{prop:reenc}
The substitution $Q'(z)=Q(z+f_0)$ identifies the bounded interpolation space for $\rr$ with the space for $\rr'$ defined by \eqref{eq:jet} on $D-I$ and
\begin{equation}\label{eq:corrected}
 Q'_j\in\Lsp_K\bigl(A-jG-(s-j)_+I\bigr),\qquad (s-j)_+=\max(s-j,0).
\end{equation}
The number of online scalar conditions becomes $(n-k)\binom{s+1}{2}$. Adding $f_0$ to each recovered message gives the original list at the original radius.
\end{proposition}
\begin{proof}
For $h\geqslant j$, $Q_h f_0^{h-j}\in\Lsp_K(A-jG)$. Translation preserves all coefficient bounds and has inverse translation by $-f_0$. At $P_i$ the substitution sends $z-r_i$ to $(z-r'_i)+(f_0-f_0(P_i))$. The second summand is in $\mathfrak m_{P_i}$, so the substitution identifies the ideals $(t_i,z-r_i)^s$ and $(t_i,z-r'_i)^s$ in the respective local polynomial rings. Membership is precisely \eqref{eq:jet}. On $I$ the new symbol is zero, leaving $v_{P_i}(Q'_j)\geqslant s-j$ for $j<s$. These conditions give \eqref{eq:corrected}. Translation of both words by $\ev_D f_0$ preserves Hamming distance.
\end{proof}

For fixed $I,s$, the bases of Proposition~\ref{prop:reuse} are now computed for $A_\rho-jG-(s-j)_+I$. We charge these bases and their local data to $T_{\rm pre,I}$. The bounds in \eqref{eq:corrected} imply the original coefficient bounds, so Lemma~\ref{lem:precision} still applies.

To recover $f_0$ we impose $f(P_i)=c_0r_i$ on $I$ with one extra constant coordinate. Injectivity on $I$ excludes nonzero solutions with $c_0=0$. For $k>0$ the row search of Proposition~\ref{prop:interp} has length $k$ and at most $\gamma+1$ coordinates. For $k=0$ we take $f_0=0$. The cost including evaluation is
\[
 \soft(\gamma^{\omega-1}k+\gamma n).
\]
Only the interpolation length changes to $(n-k)\binom{s+1}{2}$. When $k=n$, no interpolation conditions remain outside $I$. Under \eqref{eq:test}, at least one polynomial coefficient in the reduced basis representation of \eqref{eq:corrected} has a nonnegative degree bound. Set one such polynomial to $1$ and the others to $0$. Selecting this row costs $O(r)$, absorbed by the expansion cost. Omitting logarithmic factors, let $B_I$ denote the sum of the cost expressions for re-encoding, interpolation, series roots and recovery. Equations~\eqref{eq:int}--\eqref{eq:rec} give
\begin{equation}\label{eq:reencCost}
 B_I=O\left((\ell\gamma)^{\omega-1}s^2(n-k)
       +\gamma\ell sn+\ell\gamma^{\omega-1}n\right).
\end{equation}
If $n-k=o(n)$ and $s\to\infty$, then $B_I=o((\ell\gamma)^{\omega-1}s^2n)$. Indeed, after division by $(\ell\gamma)^{\omega-1}s^2n$ the three terms in \eqref{eq:reencCost} are at most $(n-k)/n$, $1/s$ and $1/s^2$, respectively. A fixed positive redundancy fraction leaves the interpolation exponent unchanged. The first list also incurs $T_{\rm pre,I}$.

\subsection{Precomputation for Plane Models}\label{sec:plane}
We now include the preparation of the data from an affine equation. On the models in Theorem~\ref{th:plane}, monomials and additional local conditions describe the coefficient spaces directly. We use this description in place of computing the general reduced bases in Construction~\ref{con:fixed}.

Let the input be a smooth geometrically integral affine equation
\begin{equation}\label{eq:plane}
 P(x,y)=y^\gamma+\sum_{i=0}^{\gamma-1}a_i(x)y^i=0,\qquad
 \deg a_i\leqslant(\gamma-i)\kappa,\quad \gamma\geqslant2,\quad\kappa\geqslant1.
\end{equation}
In the chart $T=1/x$, $V=T^\kappa y$, assume that
$B_\infty(V)=\left.T^{\gamma\kappa}P(1/T,V/T^\kappa)\right|_{T=0}$ is squarefree.
The input includes the affine places of $D$ and the divisor
\begin{equation}\label{eq:planeG}
 G=bH+E,\qquad b\geqslant0,\qquad E=\sum_{P'\in S}m_{P'}P',\qquad 1\leqslant m_{P'}\leqslant C ,
\end{equation}
where $S$ is a possibly empty set of rational affine places disjoint from $D$, and $\gamma b+\deg E=m<n$.

\begin{lemma}\label{lem:monomial}
For the model \eqref{eq:plane} and each integer $w$,
\begin{equation}\label{eq:monomial}
 \Lsp_K(wH)=\bigoplus_{i=0}^{\gamma-1}K[x]_{\leqslant w-\kappa i}y^i,\qquad
 g=1-\gamma+\frac{\kappa\gamma(\gamma-1)}2 .
\end{equation}
\end{lemma}
\begin{proof}
Each simple root at infinity gives an unramified geometric place with parameter $T$. These $\gamma$ places exhaust the fiber, so $x$ is separable. Smoothness makes the affine coordinate ring integrally closed. Every function regular away from $H$ has a unique expression $\sum_{i<\gamma}p_i(x)y^i$ by monicity. For a nonzero expression set $w'=\max_i(\deg p_i+\kappa i)$. After multiplication by $T^{w'}$, the residues at infinity are the values of a nonzero polynomial in $V$ of degree less than $\gamma$ at the $\gamma$ distinct roots of $B_\infty$. Some residue is nonzero, proving the degree bounds. For large $w$ the dimension is $\gamma(w+1)-\kappa\gamma(\gamma-1)/2$. Equating the dimension with $\gamma w+1-g$ proves the genus formula.
\end{proof}

\begin{theorem}\label{th:plane}
Fix $\gamma$ and $C$. Let the input consist of the smooth geometrically integral model \eqref{eq:plane} with squarefree $B_\infty$, the points of $D$ and $G$ as in \eqref{eq:planeG}. If \eqref{eq:test} holds and $s,\ell$ are at most polylogarithmic in $n+2$, then for any $\rr\in\F_q^n$ computing $\mathscr L(\rr,\tau)$ and its messages takes an expected $\soft(n+g)$ operations in $\F_q$, including preparation for the first word. No Riemann--Roch bases are required as input. The bound permits $|S|$ to grow with $n$.
\end{theorem}
\begin{proof}
We first choose two distinct unramified fibers disjoint from $D$ and $S$. The discriminant in $y$ is nonzero and has degree at most $\kappa\gamma(\gamma-1)$ by the weighted degree bounds on the coefficients. Equivalently, multiplying each root by $T^\kappa$ multiplies the discriminant by $T^{\kappa\gamma(\gamma-1)}$ and gives a nonzero value at $T=0$. Choose the least extension of $\F_q$ having size greater than $2(\kappa\gamma(\gamma-1)+n+|S|+2)$. Sample abscissas outside $x(D)\cup x(S)$ until two distinct squarefree fibers are found. Each trial succeeds with probability at least $1/2$ and takes $O_\gamma(n+\kappa)$ operations. Extend further by degree $\operatorname{lcm}(1,\ldots,\gamma)$ so that every specialized monic polynomial at the selected abscissas and at $x(S)$ splits. Factoring the two polynomials gives places $P_0$ and $P'$ in different fibers. The extension degree is $O_\gamma(1+\log_q(n+g+2))$. Random irreducible polynomial construction by irreducibility testing and finite-field factorization cost only polylogarithmic factors in this range \cite[Secs.~14.4--14.6 and~14.9]{MCA}. Use $X=x-x(P_0)$ as the local parameter, retaining the original $x$ in the plane equation.

To obtain a divisor of degree $N-1$ from $H$, put $w_0=\lceil(N-1)/\gamma\rceil$, $\delta=\gamma w_0-(N-1)$ and $A=w_0H-\delta P'$. In \eqref{eq:monomial} write $Q_j=\sum_{i<\gamma}p_{j,i}(x)y^i$ with $\deg p_{j,i}\leqslant w_0-jb-\kappa i$. Require zeros of order $\delta$ at $P'$ and $jm_{P''}$ at each $P''\in S$ for $Q_j$. The result is exactly \eqref{eq:coeff}. These constraints act on individual coefficients and add
\[
 (\ell+1)\delta+\binom{\ell+1}{2}\deg E
\]
to the total block length. The rank is at most $\gamma(\ell+1)$ and the total length is $O_\gamma(n(s^2+\ell^2)+\ell)$. The shifts are $jb+\kappa i$ with common bound $w_0$. Proposition~\ref{prop:interp} applies with the additional blocks.

For the local expansions at an affine place $(\alpha,\beta)$, use $x-\alpha$ if $P_y(\alpha,\beta)\ne0$, and $y-\beta$ otherwise. In the second case $P_x(\alpha,\beta)\ne0$. The ramification index equals the multiplicity of $\beta$ in $P(\alpha,y)$, since the local quotient by $x-\alpha$ has that length. Use short precision
\[
 B=\max\{s,\delta,\ell C,\gamma C+1\}
\]
at $D$, $P'$ and all places over $x(S)$. Product and remainder trees compute the $a_i$ modulo $(x-\alpha)^B$ at the distinct abscissas in $\soft_\gamma(nB+\kappa)$ operations. At each place implicit solution determines each successive coefficient by one equation with a unit multiplier. Conversion to \eqref{eq:jordan} is triangular. Both computations are polynomial in $B$ at fixed $\gamma$. The number of short expansions is $O_\gamma(n)$.

At $P_0$ shift the $a_i$ by $x(P_0)$ and use Newton iteration with $P_y$ a unit to expand $y$ and its powers through precision $\max(N,m+1)$. A divide-and-conquer shift splits a polynomial as $f_0+x^u f_1$ and combines the shifted parts using $(x(P_0)+X)^u$. This avoids division by factorials. Doubling the precision at each Newton step gives a cost $\soft_\gamma(\kappa+N+m+1)$. The same shift converts the computed coordinate polynomials before multiplication by the series. The JNSV bound with the augmented length and \eqref{eq:nrs} now give interpolation and local roots within $\soft(n+g)$ operations.

To clear the finite poles of the message functions, set
\begin{equation}\label{eq:clear}
 U=\prod_{\alpha\in x(S)}(x-\alpha)^{M_\alpha},\qquad
 M_\alpha=\max_{\substack{P''\in S\\x(P'')=\alpha}}m_{P''},\qquad J=(U)_0-E.
\end{equation}
The empty product is one. At every place over $\alpha$ the order of $U$ is the ramification index times $M_\alpha$. Hence $J$ is effective, its multiplicities are at most $\gamma C$, and $\deg J=\gamma\deg U-\deg E\leqslant\gamma\deg E$ since $\deg U\leqslant\deg E$. A product tree gives $U$. Batched evaluation of the $a_i$ and factorization at $x(S)$ identify all places of $J$ and their multiplicities.

Multiplication by $U$ identifies $\Lsp_K(G)$ with $\Lsp_K((b+\deg U)H-J)$. For a candidate $c_\lambda$ solve for $v=\sum_{i<\gamma}p_i(x)y^i$ with $\deg p_i\leqslant b+\deg U-\kappa i$, imposing the zeros of $J$ and
\[
 v-c_0 Uc_\lambda\equiv0\pmod{X^{m+1}},\qquad c_0\in K .
\]
The last coordinate has degree bound zero. Since $U$ is a unit at $P_0$, the uniqueness argument of Proposition~\ref{prop:recover} applies to $v/U$. Each solve has at most $\gamma+1$ coordinates and length $\deg J+m+1=O_\gamma(n)$. Shift $U$ at $P_0$ once for all classes.

In the $K[x]$-module at $P_0$, multiplication by $x=x(P_0)+X$ on $K[X]/(X^{m+1})$ has a single Jordan block with eigenvalue $x(P_0)$. At $P_i$ with $u_i=v_{P_i}(U)>0$, the conditions from $J$ give $v_{P_i}(v)\geqslant u_i$ since $P_i\notin S$. Use the ratio of the order-$u_i$ coefficients of $v$ and $U$ to evaluate $v/U$. At all other places use ordinary division. Multipoint remainders of $U$ and the $p_i$ to precision $\gamma C+1$ at each distinct abscissa, followed by substitution of the short local series, suffice even at ramified places. The degrees are $O(n)$, so evaluation costs $\soft(n)$ per candidate. The descent and distance tests of Section~\ref{sec:recover} finish the computation. Formula~\eqref{eq:monomial} gives $\kappa=O_\gamma(g+1)$. All factors polynomial in $B,s,\ell$ and the extension degree are polylogarithmic, proving the claim.
\end{proof}

\begin{example}\label{ex:model}
The hypothesis at infinity concerns the supplied equation. Over $\F_5$ the equation $z^2=x^4+1$ has two unramified places at infinity. For $y=z+b_0(x)$ with $\deg b_0=M>2$, the equation $(y-b_0(x))^2=x^4+1$ has boundary polynomial $(V-\operatorname{lc}(b_0))^2$ at weight $M$ and $V^2$ at larger weights. The genus remains one while the dense input size grows.
\end{example}

\section{\texorpdfstring{Online Complexity of the Three Decoders}{Online Complexity of the Three Decoders}}\label{sec:comp}
We compare upper bounds for complete list decoding at common parameters. Theorem~\ref{th:main} permits arbitrary divisors $G$ of degree $0\leqslant m<n$ disjoint from $D$. For the comparison in this section we assume $G\geqslant0$, as in the one-point recovery algorithm of \cite[Sec.~II-B and Algorithm~6]{BRS}. All divisors $G$ used for comparison in Section~\ref{sec:families} are effective.

\begingroup
Fix the code, the received word and the integers $s,\ell,\tau$ in \eqref{eq:test}. All methods return the codewords in \eqref{eq:list} together with their message functions, expressed in the basis used by the respective decoder. A prescribed change of message basis incurs a separate cost. We count expected operations in $\F_q$ using the same $\omega$ and the field conversion in Section~\ref{sec:tools}. The working fields may differ. For the BRS decoder and the BN decoder we fix the same pole $P_\infty$ and coordinate $x_\infty$ over a common field of definition. Further constant extensions preserve $\mu(P_\infty)$ by Lemma~\ref{lem:extension}.

For \rev{the New decoder,} the fixed input is Construction~\ref{con:fixed}. For both one-point algorithms, supply the pole orders of the Ap\'ery bases, the values of $x_\infty$ and the basis for $G$ on $D$, and the local expansions of the bases for $-jG$, $-1\leqslant j\leqslant\ell$, at a place as in Proposition~\ref{prop:common}(ii). We use the precision $\beta=2\ell m+N$ of \cite[Algorithm~6]{BRS}. The auxiliary evaluations used to construct the interpolation matrices are specified separately below.

For $W$ words with the same fixed data, a decoder with preparation cost $T_{\rm pre}$ and per-word upper bound $T_{\rm online}$ has total expected cost at most $T_{\rm pre}+WT_{\rm online}$, or $T_{\rm pre}/W+T_{\rm online}$ per word on average. Table~\ref{tab:cost} lists only the online terms. Theorem~\ref{th:plane} accounts separately for the first word on the stated plane models.
\par\endgroup

\subsection{Common Decoding Parameters}\label{sec:common}
Both one-point algorithms take $A=(N-1)P_\infty$. \rev{The New decoder} may use a different divisor of the same degree. For the BN decoder we specify enough auxiliary places for both the construction of the interpolation basis and its product subroutines. Put
\[
 M_E=\max\{sn+4g+\mu-1,\ sn+2g+\mu\},
\]
where $\mu$ is the least positive nongap at the chosen pole $P_\infty$.

The BN decoder computes its initial interpolating function $R$ in line~6 of \cite[Algorithm~2]{BN} by calling \textsc{Interpolate} in \cite[Algorithm~2]{BRS}. Line~7 of \textsc{Interpolate} asks for a Popov basis row whose last entry is $1$. Only the pivot is required to be monic, and it need not be in the last column. We keep the shift of line~5 and specify the row selection in Proposition~\ref{prop:common}. Example~\ref{ex:row} exhibits a basis for which the literal selection in line~7 is impossible. For the BRS decoder we instead use the shift in \cite[Lemma~V.11]{BRS} throughout \textsc{Interpolate}, since its product computations also use the minimality property in \cite[Lemma~V.13]{BRS}.

\begin{proposition}\label{prop:common}
Fix $F,D,G,\rr,s,\ell,\tau$ as in Theorem~\ref{th:main}. Assume $G\geqslant0$ and supply the data for \rev{the New decoder} and the BN decoder specified in this subsection. Suppose the working field of the BN decoder contains
\begin{enumerate}
\item a rational place $P_\infty$ outside $D$ with $\mu=\mu(P_\infty)$ and a function $x_\infty$ with pole divisor $\mu P_\infty$,
\item a finite rational place outside $\supp G$ at which $x_\infty$, after translation, has valuation one, and
\item $M_E$ distinct rational places outside $\supp D\cup\supp G\cup\{P_\infty\}$ for auxiliary evaluation.
\end{enumerate}
Then the Popov basis in \textnormal{\textsc{Interpolate}} contains a row of strictly negative shifted degree with nonzero last entry. This entry is a constant. In line~7, select any such row and divide it by its last entry. With this normalization, the BN decoder and Algorithm~\ref{alg:decode} both recover $\mathscr L(\rr,\tau)$ over $\F_q$. The root-finding bound for the BN decoder in \cite[Sec.~V-B]{BN} applies.
\end{proposition}
\begin{proof}
Let $E_{\rm aux}$ be the sum of the places in (iii). In the notation of \cite[Algorithm~1]{BN}, a call to \textsc{BasisProducts} with divisors $A',B'$ and a nonzero function $a$ requires
\[
 \begin{aligned}
 \supp E_{\rm aux}\cap(\supp A'\cup\supp B'\cup\{P_\infty\})&=\varnothing,\\
 \deg E_{\rm aux}&\geqslant\deg A'+\delta_{A'}(a)+2g+\mu,
 \end{aligned}
\]
where $\delta_{A'}(a)=-v_{P_\infty}(a)-v_{P_\infty}(A')$. Lines 3 and 4 of \cite[Algorithm~2]{BN} use $a=1$ and
\[
 (A',B')=\bigl((s-t)D,(t-s)D-tG\bigr)
 \quad\text{or}\quad (sD,-sD-tG),\qquad 0\leqslant t<s .
\]
In both cases $\delta_{A'}(1)=0$, so $sn+2g+\mu$ places suffice.

Consider the call to \textsc{Interpolate} in line~6 of \cite[Algorithm~2]{BN}. Let $K$ be the working field of the BN decoder and put $X=x_\infty$. Let $y_0,\ldots,y_{\mu-1}$ be the Ap\'ery basis over $K[X]$ of $\bigcup_{v\in\mathbb Z}\Lsp_K(G+vP_\infty)$, indexed by $\delta_G(y_i)\equiv i\pmod\mu$ \cite[Definition~III.2 and Lemma~III.3]{BRS}. Set $\delta_G(0)=-\infty$. Define the $K$-linear map $\Phi:K[X]^{1\times(\mu+1)}\to K^n$ by
\[
 \Phi(a_0,\ldots,a_{\mu-1},c)_j
 =\sum_{i=0}^{\mu-1} a_i(X(P_j))y_i(P_j)-c(X(P_j))r_j,\qquad 1\leqslant j\leqslant n .
\]
Within each group of evaluation places the abscissas are distinct, so the congruence modulo the product of the corresponding linear factors is equivalent to vanishing at each abscissa. Thus the relation module is $\ker\Phi$. The shift is $-\mat d$, where
\[
 d_i=\frac{n+2g-m-\delta_G(y_i)}{\mu}\quad (0\leqslant i<\mu),\qquad d_\mu=1 .
\]
Here we use line~5 of \textsc{Interpolate}. In \cite[Lemma~V.11]{BRS} the last component is $d_\mu=0$. The proof of \eqref{eq:predict} applies to rational shifts without change. To compute a basis for a rational shift $\sh$, order the columns by increasing fractional part of $\nu_i$, breaking ties by increasing original index, and use the integer shifts $\lfloor\nu_i\rfloor$ in that order. The rightmost maximizer then selects exactly the pivot for $\sh$. Restoring the column order and sorting rows by pivot preserves monicity and column reduction. We evaluate the degree tests with the original shift.

Put $B=(n+2g-1-m)P_\infty+G$. Since $\deg B=n+2g-1$ and $\deg(B-D)=2g-1$, Riemann--Roch gives $\dim\Lsp_K(B)-\dim\Lsp_K(B-D)=n$. Hence evaluation on $D$ maps $\Lsp_K(B)$ onto $K^n$. Choose $R_0=\sum_i b_i(X)y_i$ in this space interpolating $\rr$. The nonzero summands have distinct valuations modulo $\mu$ at $P_\infty$, so
\[
 \max_i\{\mu\deg b_i+\delta_G(y_i)\}=\delta_G(R_0)\leqslant n+2g-1-m .
\]
As $R_0$ interpolates $\rr$, the row $(b_0,\ldots,b_{\mu-1},1)$ lies in $\ker\Phi$. Its shifted degree is strictly negative since $\deg b_i-d_i\leqslant-1/\mu$ and $d_\mu=1$. By \eqref{eq:predict}, each row used with a nonzero multiplier in its Popov basis expansion has strictly negative shifted degree. At least one such row has nonzero last entry, since the last coordinate of the sum is $1$.

Now take any basis row $(a_0,\ldots,a_{\mu-1},c)$ of strictly negative shifted degree with $c\ne0$. Then $\deg c-1<0$, so $c\in K^\times$. Dividing by $c$ gives an interpolant
\[
 R=c^{-1}\sum_{i=0}^{\mu-1}a_i(X)y_i,\qquad
 \delta_G(R)\leqslant n+2g-1-m ,
\]
where $\deg a_i<d_i$ gives $\mu\deg a_i+\delta_G(y_i)<n+2g-m$ for each $i$.

Line 9 uses $A'=G$, $B'=-tG$ for $1\leqslant t\leqslant\ell$ and the function $R$ interpolating $\rr$. If $R\ne0$, the required number of places is at most
\[
 m+\delta_G(R)+2g+\mu\leqslant n+4g+\mu-1 .
\]%
For $R=0$ the product matrix is zero. Condition (iii) meets all support requirements and the input bound of \cite[Algorithm~2 and Theorem~IV.9]{BN}.

\begingroup
For clarity, the degree in the final interpolation test is measured in pole orders. Let $\boldsymbol d_Q$ have entries $\delta_{-jG}(y_i^{(-jG)})/\mu$ for the Ap\'ery elements representing $Q_j$. With $X=x_\infty$ and $\operatorname{vec}(Q)$ the concatenation of their polynomial coefficients, the distinct residues of the orders in each block give
\[
 \delta_G(Q):=\max_j\delta_{-jG}(Q_j)
       =\mu\deg_{\boldsymbol d_Q}\operatorname{vec}(Q)
\]
as in \cite[Lemma~V.25]{BRS}. Thus in the test corresponding to line~7 of \cite[Algorithm~7]{BRS} we proceed precisely when $\mu\deg_{\boldsymbol d_Q}\operatorname{vec}(Q)<N$. The factor $\mu$ converts shifted polynomial degree to pole order. We use this convention for both one-point algorithms.
\par\endgroup
The weighted degree test of the BN decoder \cite[Secs.~II and~V-A]{BN} imposes
\[
 Q_j\in\Lsp_K\bigl((N-1)P_\infty-jG\bigr).
\]
The coefficient divisor has degree $N-1-jm$ in either construction. Proposition~\ref{prop:finite} and Lemma~\ref{lem:gs} therefore give a nonzero interpolant vanishing at all required messages in both cases. Dividing \eqref{eq:test} by $\ell+1$ gives a bound for the precision $\beta$ in \cite[Algorithm~6]{BRS}, namely
\[
\ell m<2(N-g)-\frac{ns(s+1)}{\ell+1}<2N,\qquad \beta=2\ell m+N<5N\leqslant5sn .
\]
The cost analysis of the BN decoder in \cite[Sec.~V-B]{BN} applies with this bound on $\beta$ at the original $\ell$, even if the selected polynomial has smaller $z$-degree. After recovery, both algorithms retain precisely the vectors in $\F_q^n$ within distance $\tau$. The descent argument in Section~\ref{sec:recover} applies over either working field.
\end{proof}

At genus zero the two lower bounds in $M_E$ differ by one. For example, at $t=0$ in line 3, the inner call needs $sn+1$ places since $\mu=1$. For $g\geqslant1$, one has $M_E=sn+4g+\mu-1$.

A function realizing $\mu$ is separable. Inseparability over a perfect constant field would give $x_\infty\in F_\eta^p$ in characteristic $p$, contradicting minimality of $\mu$. The different excludes at most $2g-2+2\mu$ geometric places for (ii). With $S_G$ as in Remark~\ref{rem:aux}, a sufficient Hasse--Weil condition for (ii) and (iii) is
\begin{equation}\label{eq:places}
 |K|+1-2g\sqrt{|K|}>n+S_G+1+(2g-2+2\mu)+M_E .
\end{equation}
Here $K$ denotes the working field of the BN decoder. The pole $P_\infty$ may belong to $\supp G$ provided $P_\infty\notin\supp D$. Thus \eqref{eq:test} alone controls the precision used by the BN decoder. For instance, at $g=0$, $n=100$, $m=40$ and $(s,\ell,\tau)=(1,3,10)$, the two sides of \eqref{eq:test} are $120$ and $100$, although $\ell m=120>sn$.

\begingroup
On the auxiliary set of size $M_E$ the BN decoder uses the values of $x_\infty$ and the Ap\'ery bases for $-tG$ ($-1\leqslant t\leqslant\ell$), $(t-s)D-tG$ and $-sD-tG$ ($0\leqslant t<s$), as in \cite[Algorithm~2]{BN}. In particular the interpolation of $\rr$ uses values on $D$, whereas the product computations use the auxiliary set.

For the BRS decoder we use a separate set of distinct rational places disjoint from $D$, $\supp G$ and $P_\infty$. Following \cite[Sec.~VI]{BRS}, we take its size to be
\begin{equation*}\tag{26a}\label{eq:brsdata}
 M_{\rm BRS}=\max\left\{
 \begin{aligned}
  &m+(\ell+3)(2g-1)+(s+1)n+2+\mu,\\
  &(\ell+1)m+4g+(s+1)n
 \end{aligned}\right\}.
\end{equation*}
Supply the values there of $x_\infty$, the Ap\'ery bases for $-tG$ ($-1\leqslant t\leqslant\ell$), and the two generators for each divisor $-(s-u)_+D-uG$, $0\leqslant u\leqslant\ell$, from \cite[Corollary~IV.5]{BRS}. In genus zero one may repeat the single generator described in Appendix~\ref{app:rows}. The sets may overlap. Condition~\eqref{eq:places} with $M_E$ replaced by $\max(M_E,M_{\rm BRS})$ suffices for both sets in a common field. A comparison involving only \rev{the New decoder} and the BN decoder does not require \eqref{eq:brsdata}.
\par\endgroup

\subsection{Online Complexity Bounds}\label{sec:bounds}
The two bounds in \cite[Theorem VI.1]{BRS} are $\soft(\ell^{\omega+1}\mu^{\omega-1}(n+g))$ for the original generators and $\soft(s\ell^\omega\mu^{\omega-1}(n+g))$ for the alternative generators. We use the latter throughout. The bound in \cite[Sec. V]{BN} includes both terms of \eqref{eq:bncost}. We now verify that these two published orders still hold with the row choices, degree tests and common output specified here.

Table~\ref{tab:cost} counts operations after each method has received its own fixed data. All three columns use the same matrix multiplication exponent and the field conversion in Section~\ref{sec:tools}.

\begin{proposition}\label{prop:cost}
Under the assumptions of Proposition~\ref{prop:common}, the expected online costs of \rev{the New decoder} and the BN decoder are bounded by $\soft(B_{\mathrm{New}})$ and $\soft(B_{\mathrm{BN}})$, respectively, where
\begin{align}
 B_{\mathrm{New}}&=s^2\ell^{\omega-1}\gamma^{\omega-1}n,\label{eq:newcost}\\
 B_{\mathrm{BN}}&=s^2\ell^{\omega-1}\mu^{\omega-1}(n+g)+(\ell\mu)^\omega.\label{eq:bncost}
\end{align}
The first term of \eqref{eq:bncost} absorbs the second when $\ell\mu=O(s^2(n+g))$. If the additional data in \eqref{eq:brsdata} are supplied for the same pole and the same parameters, the BRS decoder returns the same complete list in expected $\soft(B_{\rm BRS})$ online operations, where $B_{\rm BRS}=s\ell^\omega\mu^{\omega-1}(n+g)$.
\end{proposition}

\begin{table}[H]
\centering\small
\caption{Online decoding costs}\label{tab:cost}
\begin{tabular*}{\linewidth}{@{\extracolsep{\fill}}llll@{}}
\toprule
Stage & \rev{New decoder} & BN decoder \cite{BN} & BRS decoder \cite{BRS}\\
\midrule
Interpolation & $B_{\mathrm{New}}$ & $B_{\mathrm{BN}}$ & $B_{\rm BRS}$\\
Expansion and series roots & $s\ell\gamma n$ & $s\ell\mu n$ & $s\ell\mu n$\\
Message recovery & $\ell\gamma^{\omega-1}(m+1)$ & $\ell\mu^{\omega-1}(n+g)$ & $\ell\mu^{\omega-1}(n+g)$\\
Evaluation and filtering & $\ell\gamma n$ & $\ell\mu(n+g)$ & $\ell\mu(n+g)$\\
\midrule
Total & $B_{\mathrm{New}}$ & $B_{\mathrm{BN}}$ & $B_{\rm BRS}$\\
\bottomrule
\end{tabular*}
\par\smallskip
\begin{minipage}{\linewidth}
\footnotesize\raggedright
The bounds omit logarithmic factors. All three decoders use the same $(s,\ell,\tau)$ and their own precomputed data. The BN decoder uses Proposition~\ref{prop:common}. The BRS decoder uses the alternative generators and the row selection of Appendix~\ref{app:rows}. The last three stages in both one-point columns use the precision estimate in the proof of Proposition~\ref{prop:common}.
\end{minipage}
\end{table}

\begin{proof}
Equations~\eqref{eq:int}--\eqref{eq:rec} give the column for \rev{the New decoder}. Riemann--Roch gives $\mu\leqslant g+1$, so $M_E=O(s(n+g))$.

The Riemann--Roch calculation in Proposition~\ref{prop:common} shows that $\Phi$ is onto even on rows with $c=0$. Hence $\ker\Phi$ has codimension $n$ over $K$. If $h_0,\ldots,h_\mu$ are the invariant factors of its basis matrix, Smith normal form gives $\sum_i\deg h_i=n$, the degree of the determinant. In Popov form, the product of the pivots is the unique term of highest degree in the determinant, since every other entry in a pivot column has smaller degree. Thus the column degrees sum to $n$. The matrix has at most $(\mu+1)(n+\mu+1)$ coefficients. Scanning the rows and normalizing one of them takes $O(\mu(n+\mu))$ operations. Since $\mu\leqslant g+1$ and $\omega>2$, this cost is absorbed by $\soft(\mu^{\omega-1}(n+g))$.

The BN decoder constructs its basis in $\soft(s^2\ell\mu^{\omega-1}(n+g))$ operations. This follows from \cite[Theorem~IV.9]{BN} with $M_E$ auxiliary places. Of its $d=(\ell+1)\mu$ columns, only the first $s\mu$ can have positive degree, each of degree $O(s(n+g)/\mu)$. Thus the column degrees sum to $O(s^2(n+g))$. Rounding the average degree up in \cite[Theorem~III.15]{BN} bounds the shifted Popov cost, up to logarithmic factors, by

\begingroup
\[
 d^\omega\left\lceil\frac{s^2(n+g)}{d}\right\rceil
 \leqslant d^{\omega-1}s^2(n+g)+d^\omega
 =O(B_{\rm BN}).
\]
The construction cost is absorbed since $\ell\leqslant\ell^{\omega-1}$. For the BRS decoder, the alternative generating set in \cite[Remark~IV.7]{BRS} limits the powers of the initial interpolating function to $s$. Appendix~\ref{app:rows} verifies its coefficient recovery and the bound $\soft(B_{\rm BRS})$ for interpolation. Both bases span the same one-point interpolation module. By the predictable-degree property the minimal shifted row passes the pole-order test in Proposition~\ref{prop:common}.

Each nonzero coefficient $Q_j$ has polynomial coordinates of degree at most $(N-1-jm)/\mu$ by its pole-order bound. For both algorithms, expanding the coefficients and computing the local roots in \cite[Algorithm~6]{BRS} cost $\soft(\ell\mu\beta)$ and expected $\soft(\ell\beta)$, respectively, by \cite[Sec.~V-B]{BN} and \eqref{eq:nrs}. Since $\beta<5sn$, their sum is $\soft(s\ell\mu n)$. The conversion of at most $\ell$ local candidates to messages costs $\soft(\ell\mu^{\omega-1}(n+g))$ by \cite[Proposition~V.33]{BRS}. Thus Table~\ref{tab:cost} uses the same root analysis for both columns. Lemma~\ref{lem:precision} would also permit precision $N$ for the filtered list, without changing these orders.
\par\endgroup

For both one-point algorithms, the representation \cite[Sec.~II]{BN} gives message coordinate degrees $O((m+g)/\mu+1)$. With the values of the $\mu$ generators stored on $D$, multipoint evaluation and combination cost $\soft(\ell\mu(n+g))$. The second term of \eqref{eq:bncost} divided by the first is $\ell\mu/(s^2(n+g))$.
\end{proof}

\subsection{Comparison of Upper Bounds}\label{sec:gain}
We first compare the explicit expressions \eqref{eq:newcost} and \eqref{eq:bncost} for the two upper bounds. The ratio concerns arithmetic estimates for the two algorithms.

\begin{proposition}\label{prop:ratio}
Under the hypotheses of Proposition~\ref{prop:cost},
\begin{equation}\label{eq:ratio}
 \frac{B_{\mathrm{New}}}{B_{\mathrm{BN}}}
 =\left(\frac{\gamma}{\mu}\right)^{\omega-1}
   \frac{s^2 n}{s^2(n+g)+\ell\mu}
 \leqslant\left(\frac{\gamma}{\mu}\right)^{\omega-1}.
\end{equation}
If $\gamma=o(\mu)$, the ratio tends to zero. If $g=O(n)$, $s,\ell$ are polylogarithmic in $n$, $\gamma=\Theta(n^\alpha)$ and $\mu=\Theta(n^\beta)$ with $0\leqslant\alpha<\beta\leqslant1$, the exponents differ by $(\beta-\alpha)(\omega-1)$.

\begingroup
With the additional data for the BRS decoder of Proposition~\ref{prop:cost}, one also has
\[
 \frac{B_{\rm BN}}{B_{\rm BRS}}
 =\frac{s}{\ell}+\frac{\mu}{s(n+g)},\qquad
 \frac{B_{\rm New}}{B_{\rm BRS}}
 =\frac{s}{\ell}\left(\frac{\gamma}{\mu}\right)^{\omega-1}\frac{n}{n+g}.
\]
\par\endgroup
\end{proposition}
\begin{proof}
Factoring $(\ell\gamma)^{\omega-1}$ in \eqref{eq:newcost} and $(\ell\mu)^{\omega-1}$ in \eqref{eq:bncost} gives \eqref{eq:ratio}. Its second factor is at most one. Under the power-law assumptions, $s^2 n$ and $s^2(n+g)+\ell\mu$ have order $n$ up to polylogarithmic factors. The exponents are $1+\alpha(\omega-1)$ and $1+\beta(\omega-1)$. Dividing both terms of \eqref{eq:bncost} and the single term of \eqref{eq:newcost} by $s\ell^\omega\mu^{\omega-1}(n+g)$ yields the other two identities.
\end{proof}

If $g=O(n)$, $\ell\mu=O(s^2n)$ and $\gamma=\Theta(\mu)$, the ratio in \eqref{eq:ratio} is $\Theta(1)$. Even $\gamma=o(\mu)$ may give only a logarithmic difference. To isolate the effect of the projection, one can also apply Theorem~\ref{th:main} to $x_\infty$ under Proposition~\ref{prop:common}. The ratio of the two instances of \eqref{eq:newcost} is then exactly $(\gamma/\mu)^{\omega-1}$. Neither comparison gives a lower bound on the running time of any decoder. In particular, $s/\ell$ alone compares only the first term of \eqref{eq:bncost} with $B_{\rm BRS}$. When $\ell=s$, these terms coincide. If $\gamma=\mu$, the cost expressions for \rev{the New decoder} and the BN decoder can still differ because they use different interpolation procedures and fixed data.

\subsection{Choice of the Rational Place in the Beelen--Neiger Algorithm}\label{sec:pole}
An improved bound for a specified $P_\infty$ need not hold after optimizing the choice of the pole. We identify a geometric condition that gives a uniform comparison.

\begin{definition}\label{def:mu}
For a rational place $P$, the Weierstrass semigroup is
\[
 H(P)=\{a\in\mathbb Z_{\geqslant0}:(f)_\infty=aP
          \text{ for some } f\in F^\times\},\qquad
 \mu(P)=\min(H(P)\setminus\{0\}).
\]
A pole is eligible if it is rational over the working field and lies outside $\supp D$. If $\mathbb P_F^{(1)}\setminus\supp D$ is nonempty, put
\[
 \mu_{\min}(F,D)=\min_{P\in\mathbb P_F^{(1)}\setminus\supp D}\mu(P).
\]
\end{definition}

The expression \eqref{eq:bncost} increases with $\mu$. When the auxiliary data are available for a minimizing place, \eqref{eq:ratio} with $\mu_{\min}(F,D)$ compares with the smallest expression over the original field.

\begin{lemma}\label{lem:extension}
Constant extension preserves the Weierstrass semigroup at every originally rational place. A decrease of the minimum over eligible poles requires a newly rational place.
\end{lemma}
\begin{proof}
For $a>0$, membership in $H(P)$ is equivalent to
$\dim\Lsp(aP)>\dim\Lsp((a-1)P)$. Both dimensions are unchanged by scalar extension. All originally eligible rational places remain eligible.
\end{proof}

\begin{proposition}\label{prop:cs}
Suppose $F/\F_q(x)$ is separable of degree $\gamma>1$ with no proper intermediate field. At each rational place $P$ that is not totally ramified,
\begin{equation}\label{eq:cs}
\mu(P)\geqslant 1+\frac{g}{\gamma-1}.
\end{equation}
At a totally ramified rational place one has $\mu(P)\leqslant\gamma$.
\end{proposition}
\begin{proof}
Take $f$ with $(f)_\infty=\mu(P)P$. A rational function of $x$ with a pole at $P$ has poles at every place over the underlying place of $\F_q(x)$. Since $P$ is rational, failure of total ramification implies that at least one other place occurs in the fiber. Thus $f\notin\F_q(x)$ and the intermediate-field hypothesis gives $F=\F_q(x,f)$. Castelnuovo--Severi for the two rational subfields \cite[Theorem~3.11.3]{Sti} gives $g\leqslant(\gamma-1)(\mu(P)-1)$. In the totally ramified case a function on the line with a simple pole at the image pulls back to one with pole divisor $\gamma P$.
\end{proof}

Consequently, if every eligible place satisfies \eqref{eq:cs} and $\gamma(\gamma-1)=o(g)$, then $\gamma=o(\mu_{\min})$. For the same comparison over arbitrary constant extensions, it suffices to assume geometric primitivity, meaning absence of proper intermediate fields after extension to an algebraic closure, and absence of totally ramified geometric places outside $D$. For a restricted range of extensions one need only check the places rational over those fields. For a hyperelliptic function field, Proposition~\ref{prop:cs} determines the least positive nongap at every rational place.

\begin{corollary}\label{cor:hyp}
Let $F/\F_q$ be a hyperelliptic function field of genus $g\geq 2$ with a separable quadratic extension $F/\F_q(x)$. For every rational place $P$ of $F$,
\[
 \mu(P)=\begin{cases}
 2, & \text{if $P$ is ramified in $F/\F_q(x)$},\\
 g+1, & \text{if $P$ is unramified in $F/\F_q(x)$}.
 \end{cases}
\]
\end{corollary}
\begin{proof}
Every ramified place in a quadratic extension is totally ramified. Hence Proposition~\ref{prop:cs} gives $\mu(P)\leq 2$ in the ramified case. Equality follows since a function of degree one would force $F$ to have genus zero. In the unramified case, Proposition~\ref{prop:cs} with $\gamma=2$ gives $\mu(P)\geq g+1$, while Riemann--Roch gives $\dim\mathcal L((g+1)P)\geq 2$.
\end{proof}

Thus, if at least one eligible pole exists, then
\[
 \mu_{\min}=\begin{cases}
 2, & \text{if some eligible pole is ramified},\\
 g+1, & \text{otherwise}.
 \end{cases}
\]
Suppose that $g=\Theta(n)$ and that $s$ and $\ell$ are polylogarithmic in $n$. Under the hypotheses of Proposition~\ref{prop:ratio}, the degree-two projection gives an expected online bound of $\soft(n)$. If every eligible pole is unramified, the BN decoder has an online bound of $\soft(n^\omega)$ for every such choice. If an eligible ramified pole exists, choosing it gives the BN decoder the same exponent as the degree-two projection. A constant field extension can therefore eliminate the difference in exponents by making a ramified place outside $\operatorname{supp}D$ rational.

\section{BBGS Codes and Other Function Fields}\label{sec:families}
We first compute the projection degree and a single-pole degree on the basic function field of a BBGS tower. We then construct families on which every eligible single-pole degree is large over the specified working fields.

\subsection{BBGS Function Fields and Code Parameters}\label{sec:bbgs}
We use the basic function field of the tower in \cite[Sec.~2]{BBGS} and the divisors described in \mbox{\cite[Propositions~2--4]{Hu}}. We follow the proposition numbering of the preprint version of \cite{Hu}. Fix $c=2b+1\geqslant5$, put $a=b+1$, and let $q_0$ vary through powers of primes $p\nmid a$. Put $q=q_0^c$ and $T_j(Z)=\sum_{i=0}^{j-1} Z^{q_0^i}$. The tower level and $c$ remain fixed as $q_0$ grows.

\begin{construction}\label{con:bbgs}
Let $F=\F_q(x,y)$ be given by
\begin{equation}\label{eq:bbgs}
 T_b\left(\frac{y^{q_0^a}}{x}\right)+T_a\left(\frac{y}{x^{q_0^b}}\right)=1.
\end{equation}
Take $D$ to be the sum of all places over the nonzero elements of $\F_q$. To distinguish the divisors in \cite{Hu} from the evaluation places and the auxiliary place, we use the following notation
\[
\renewcommand{\arraystretch}{1.18}\begin{array}{lcccc}
\noalign{\hrule height .8pt}
 \text{Notation in \cite{Hu}}&P_1&P_0&Q&V\\ \hline
 \text{Our notation}&P_\star&P_{\rm rem}&Q_\infty&V\\
 \text{Degree}&1&q_0^{a-1}-1&q_0^{b-1}&q_0-1\\
\noalign{\hrule height .8pt}
\end{array}
\]
and write $N_j=(q_0^j-1)/(q_0-1)$. In particular, we write $P_{\rm rem}$ for the divisor denoted by $P_0$ in \cite{Hu} and reserve $P_0$ for the auxiliary place in Definition~\ref{def:proj}.
\end{construction}

The divisor formulas and genus computation in \cite[Propositions~2--3]{Hu} and \cite[Corollary~2.7]{BBGS} give
\begin{align}
 (x)&=P_\star+P_{\rm rem}+q_0^{a-1}N_b V-q_0^a Q_\infty,\label{eq:divx}\\
 (y)&=q_0^b(P_\star+P_{\rm rem})-q_0^{b-1}N_a V-Q_\infty,\nonumber\\
 2g&=(q_0^c-2)(q_0^{a-1}+q_0^{b-1}-2)+(q_0^c-q_0).\label{eq:genus}
\end{align}
It follows that $\gamma=\deg(x)_\infty=q_0^{a+b-1}=q_0^{c-1}$. For each $\alpha\in\F_q^\times$ the equation specializes to $T_c(y/\alpha^{q_0^b})=1$ on $\F_q$, using $\alpha^{q_0^c}=\alpha$. The trace is surjective with kernel of size $q_0^{c-1}$. The derivative in $y$ is $\alpha^{-q_0^b}\ne0$, so all evaluation places are unramified. Thus
\begin{equation}\label{eq:bbgssize}
 n=(q_0^c-1)q_0^{c-1},\qquad
 g=\Theta(q_0^{c+b})=o(n).
\end{equation}
Any evaluation place serves as $P_0$ after translation. In the divisor calculations $x$ always denotes the original coordinate of \eqref{eq:bbgs}. Any rational map over $\F_q$ of degree $e$ satisfies $n\leqslant e(q+1)$. Since $2q_0^{c-1}<q+1$, we get $\lceil n/(q+1)\rceil=q_0^{c-1}$. The chosen projection therefore attains the $\F_q$-gonality.

\subsection{Complexity Exponents for a Fixed Pole}\label{sec:fixed}
The possible orders of the monomials in \cite[Proposition~6]{Hu} determine the first positive nongap at $P_\star$. The integer rounding in the basis conditions is needed for the exact value.

\begin{lemma}\label{lem:bbgspole}
For Construction~\ref{con:bbgs},
\begin{equation}\label{eq:bbgspole}
 \mu(P_\star)=q_0^c-q_0^{b+1}+q_0^b .
\end{equation}
If $p$ is odd and divides $b$, then $P_\star$ is the only rational place outside $D$ over $\F_q$.
\end{lemma}
\begin{proof}
Put $M=q_0^c-1$ and
\[
 u=a^{-1}-\frac{y^{q_0^a}}x-\frac{y^{q_0}}{x^{q_0^a}},\qquad
 z_0=\frac y{x^{q_0^b}},\qquad w=\frac{y^{q_0^a}}{xu}.
\]
By \cite[Proposition~4]{Hu},
\begin{equation}\label{eq:hu}
 \begin{aligned}
 (u)&=MP_\star-N_c V,\\
 (z_0)&=M Q_\infty-q_0^{b-1}N_c V,\\
 (w)&=M P_{\rm rem}-(q_0^b-1)N_c V .
 \end{aligned}
\end{equation}
The monomials $x^iz_0^jw^h$ in the basis of $\Lsp(d_0P_\star+v_0 V)$ given in \cite[Proposition~6]{Hu} satisfy
\begin{equation}\label{eq:lattice}
 \begin{aligned}
 h=\lceil-i/M\rceil,\qquad j=\lceil q_0^a i/M\rceil,\qquad i&\geqslant-d_0,\\
 q_0^b N_b i-q_0^{b-1}N_c j-(q_0^b-1)N_c h&\geqslant-v_0 .
 \end{aligned}
\end{equation}
By \eqref{eq:divx} and \eqref{eq:hu}, the order at $P_\star$ of each basis monomial is $i$. For a given $i$, the other exponents in \eqref{eq:lattice} are unique. Thus the orders are distinct. For $0<d_0<M$, the integer $d_0$ is a nongap at $P_\star$ if and only if the choice $v_0=0$, $i=-d_0$ satisfies \eqref{eq:lattice}.

Put $r=q_0^b$, $B=q_0^a=q_0r$ and $e=M-d_0$, so $M=Br-1$. Define
\[
 t=\left\lceil\frac{Be}{M}\right\rceil,\qquad v=rt-e .
\]
Since $rt\geqslant rBe/M=e+e/M$, we have $v\geqslant1$. The other two exponents are $h=1$ and $j=t-B$. Multiplication of the last inequality in \eqref{eq:lattice} by $q_0-1$ gives
\begin{align*}
 0&\leqslant-r(r-1)d_0-\frac{r}{q_0}M(t-B)-(r-1)M\\
  &=M-\frac{r}{q_0}(B-1)t-r(r-1)v .
\end{align*}
For $t\geqslant q_0$, the last expression is at most $M-r(B-1)-r(r-1)=-(r-1)^2<0$. Hence $t\leqslant q_0-1$ and
\[
 e=rt-v\leqslant(q_0-1)r-1,\qquad d_0\geqslant q_0^c-q_0^{b+1}+q_0^b.
\]
For $e=(q_0-1)r-1$ we have
\[
 \frac{Be}{M}=q_0-1-\frac{B-q_0+1}{M},\qquad 0<B-q_0+1<M .
\]
Thus $t=q_0-1$ and $v=1$. The expression in the nongap test is $2r-1-r/q_0>0$. The corresponding monomial attains the bound.

By \cite[Proposition~3]{Hu}, $P_{\rm rem}$ has no rational place, $Q_\infty$ contains a rational place exactly when $p\nmid b$, and $V$ contains rational places only in characteristic two. Together with $P_\star$, these divisors exhaust the possibilities outside $D$.
\end{proof}

\begingroup
\begin{proof}[Second proof of Lemma~\ref{lem:bbgspole}]
We determine the entire Weierstrass semigroup at $P_\star$ by counting gaps. This proof uses \eqref{eq:bbgs}--\eqref{eq:genus} and does not require the basis theorem in \cite[Proposition~6]{Hu}.

Write $r=q_0^b$, $B=q_0^a=q_0r$, $M=Br-1$, $d=q_0-1$ and $C=N_c=M/d$. Put $z_0=y/x^r$, $Y=y^B/x=x^M z_0^B$ and $u=a^{-1}-Y-z_0^{q_0}$. Then \eqref{eq:bbgs} gives
\[
 T_b(u)=b/a-T_b(Y)-T_b(z_0^{q_0})=z_0-a^{-1}.
\]
At $x=0$ with $z_0$ finite the equation is $T_a(z_0)=1$ and the derivative with respect to $z_0$ is $1$. Hence $x$ is a uniformizer at the point $P_\star$ with $z_0=a^{-1}$. Since $T_a(z_0-a^{-1})=-T_b(Y)$, one has $v_{P_\star}(z_0-a^{-1})=M$ and $v_{P_\star}(u)=M$. From \eqref{eq:divx} we obtain
\[
 (z_0)=M Q_\infty-q_0^{b-1}C V .
\]
The highest power in $T_b$ shows that $(u)_\infty=CV$. Its degree is $M$, so $(u)=MP_\star-CV$ and $M\in H(P_\star)$.

For $0\leqslant i<M$ set
\[
 j_i=\left\lceil\frac{Bi}{M}\right\rceil,\quad
 L_i=\frac{r}{q_0}Cj_i-rN_b i,\quad
 t_i=\left\lceil\frac{L_i}{C}\right\rceil,\quad w_i=Mt_i-i .
\]
The divisor of $x^i z_0^{j_i}u^{-t_i}$ is
\[
 -w_iP_\star+iP_{\rm rem}+(Mj_i-Bi)Q_\infty+(Ct_i-L_i)V.
\]
All coefficients away from $P_\star$ are nonnegative. Since
$L_i/C=(r/q_0)j_i-r(r-1)i/M\geqslant ri/M$, we have $w_0=0$ and $w_i>0$ for $i>0$. Thus the $M$ progressions $w_i+M\mathbb Z_{\geqslant0}$ lie in $H(P_\star)$ and occupy distinct residue classes modulo $M$.

We count the nonnegative integers omitted by these progressions. Coprimality of $B$ and $M$ gives $\sum_{i=0}^{M-1}j_i=(B+1)(M-1)/2$ by summing the nonzero residues of $Bi$ modulo $M$. Also,
\[
 \gcd(r(r-1),M)=\gcd(q_0^b-1,q_0^c-1)=d
\]
since $\gcd(b,c)=1$. The fractional parts of $r(r-1)i/M$ are therefore $0,1/C,\ldots,(C-1)/C$, each occurring $d$ times. As $r/q_0$ is integral,
\[
 \begin{aligned}
 \sum_{i=0}^{M-1}t_i
 &=\frac{r}{q_0}\sum_{i=0}^{M-1}j_i
      -\sum_{i=0}^{M-1}\left\lfloor\frac{r(r-1)i}{M}\right\rfloor\\
 &=\frac{(r+r/q_0)(M-1)+M-d}{2}.
 \end{aligned}
\]
For $i>0$ the first positive integer congruent to $-i$ is $M-i$. There are $t_i-1$ omitted integers in this class. Their total is
\[
 \sum_{i=1}^{M-1}(t_i-1)
 =\frac{(r+r/q_0-2)(M-1)+M-d}{2}=g
\]
by \eqref{eq:genus}. By Riemann--Roch, $\dim\Lsp(kP_\star)=k+1-g$ for $k\geqslant2g$, and successive dimensions increase by one exactly at the positive nongaps. Hence there are exactly $g$ gaps and
\[
 H(P_\star)=\bigcup_{i=0}^{M-1}\bigl(w_i+M\mathbb Z_{\geqslant0}\bigr).
\]

For $0<i<M$ one has $w_i<M$ exactly when $t_i=1$, or equivalently $L_i\leqslant C$. Put $t=j_i$ and $v=rt-i$. Then $v\geqslant1$ since $rt\geqslant i+i/M$. Multiplying $L_i\leqslant C$ by $d$ and substituting $i=rt-v$ gives
\[
 0\leqslant M-(r/q_0)(B-1)t-r(r-1)v .
\]
For $t\geqslant q_0$ the right side is at most $-(r-1)^2$. Hence $i\leqslant(q_0-1)r-1$. At $i=(q_0-1)r-1$, the equality $Bi/M=q_0-1-(B-q_0+1)/M$ gives $t=q_0-1$ and $v=1$, with positive slack $2r-1-r/q_0$. The smallest positive nongap is consequently $M-((q_0-1)r-1)$, as asserted in \eqref{eq:bbgspole}.

Finally, suppose $p$ is odd and $p\mid b$. For $z\in\F_q$ satisfying $T_j(z)=1$, the identity $T_j(z)^{q_0}-T_j(z)=z^{q_0^j}-z$ puts $z$ in $\F_{q_0}$ whenever $\gcd(j,c)=1$. At $P_\star+P_{\rm rem}$ this gives the unique rational residue $z_0=a^{-1}$, with a unique branch by the derivative calculation above. At $Q_\infty$ the residue of $Y$ would satisfy $T_b(Y)=1$, impossible since $p\mid b$. At a place of $V$ the leading terms of $T_b(Y)$ and $T_a(z_0)$ must cancel. Thus the unit
\[
 \frac{Y^{q_0^{b-1}}}{z_0^{q_0^{a-1}}}
   =\bigl(x^{q_0^{b-1}N_a}y^{q_0^{a-1}N_b}\bigr)^{q_0-1}
\]
has residue $-1$. A $(q_0-1)$st power in $\F_q^\times$ has norm $1$ to $\F_{q_0}$, whereas the norm of $-1$ is $-1$ since $c$ is odd. This excludes rational places in $V$. All other rational places lie in $D$.
\end{proof}
\par\endgroup

\begin{corollary}\label{cor:bbgs}
Take $G=\lfloor Rn\rfloor P_\star$ with $0<R<1$ fixed. For fixed $\lambda>0$ and all sufficiently large $n$, at radius
\begin{equation}\label{eq:familyradius}
 \tau=\lfloor n(1-\sqrt R-(\log n)^{-\lambda})\rfloor ,
\end{equation}
the expected online bounds for \rev{the New decoder} and for the BN decoder with pole $P_\star$ are, respectively,
\begin{equation}\label{eq:exps}
 \soft\left(n^{1+\frac{c-1}{2c-1}(\omega-1)}\right),\qquad
 \soft\left(n^{1+\frac{c}{2c-1}(\omega-1)}\right).
\end{equation}
The algorithms use identical interpolation parameters and the bounds count $\F_q$-operations.
\end{corollary}
\begin{proof}
By \eqref{eq:bbgssize}, $g/n$ is bounded and $n=\Theta(q_0^{2c-1})$. Theorem~\ref{th:johnson} gives $s,\ell=O((\log n)^\lambda)$ with $\ell m\leqslant sn$. For the BN decoder use $K=\F_{q^4}$, retaining $P_\star$. The Hasse--Weil lower bound $q^4+1-2gq^2$ is asymptotic to $q^4$, since $g=o(q^2)$. This exceeds the right side of \eqref{eq:places} for large $n$. Lemma~\ref{lem:extension} preserves $\mu(P_\star)=\Theta(q_0^c)$ from Lemma~\ref{lem:bbgspole}. Substituting the two degrees into Proposition~\ref{prop:ratio} gives \eqref{eq:exps}.
\end{proof}

The difference of exponents is $(\omega-1)/(2c-1)$. For $c=5$ the exponents are $1+4(\omega-1)/9$ and $1+5(\omega-1)/9$. Even when $P_\star$ is the only original choice, the estimate for the BN decoder in \eqref{eq:exps} does not minimize over places newly rational over $\F_{q^4}$. Such a comparison would require a uniform nongap estimate. The degree $\gamma$ grows here, so Theorem~\ref{th:plane} gives no bound on the cost of preparing the BBGS bases. For the same fixed pole, the size of the auxiliary set in \eqref{eq:brsdata} for the BRS decoder is $O((n+g)(\log n)^\lambda)$. The same field therefore supplies the required places. With these data, the online bound for the BRS decoder has the second exponent in \eqref{eq:exps}.

\subsection{A BBGS Code of Length 496}\label{sec:496}
We specialize to $q_0=2$, $c=5$, $a=3$ and $b=2$. Then $q=32$, $g=75$, $n=496$ and $\gamma=16$. For $G=324P_\star$, we have $k=250$ and $d^*=172$. We compare the three representations at radius $90$ and construct a received word with at least two messages at radius $93$.

\begin{example}\label{ex:496}
The two rational places outside $D$ are $P_\star$ and $V$ by \cite[Proposition~3]{Hu}. The coefficients of $(x^iz_0^jw^h)$ at $P_\star,P_{\rm rem},Q_\infty,V$ are
\[
 (i,\ i+31h,\ -8i+31j,\ 12i-62j-93h).
\]
By \eqref{eq:bbgspole}, $\mu(P_\star)=32-8+4=28$. In fact $(i,j,h)=(-28,-7,1)$ gives $(-28,3,7,5)$.

For $\Lsp(25V)$ every basis term has $0\leqslant i\leqslant25$, since a nonzero section has at most $25$ zeros at $P_\star$. Thus $h=0$ and $j=\lceil8i/31\rceil$. For $i>0$ the pole order $62j-12i$ is at least $4i$, so $i\leqslant6$. The orders for $i=1,\ldots,6$ are $50,38,26,76,64,52$. Only the constant remains. The function $x^3z_0$ realizes order $26$, proving $\mu(V)=26$.

The designed distance $172$ guarantees unique decoding up to radius $\lfloor(172-1)/2\rfloor=85$. At $(s,\ell,\tau)=(22,27,90)$ the surplus in \eqref{eq:test} is
\[
 28(22\cdot406-75)-324\binom{28}{2}-496\binom{23}{2}=36 .
\]
Here $\ell m=8748<10912=sn$. Increasing $\tau$ to $91$ at fixed $s,\ell$ reduces the surplus to $-580$. Thus $90$ is the largest radius certified by \eqref{eq:test} for this pair. The designed Johnson radius is $496-\sqrt{496\cdot324}\simeq95.121$.

Every coefficient divisor has degree at least $8931-27\cdot324=183$. Subtracting the pole divisor of any of the three coordinates leaves degree at least $183-28=155>2g-2$. By Riemann--Roch the dimension drop is exactly the degree of the pole divisor. In \eqref{eq:strings}, subtracting the pole divisor lowers each polynomial degree bound by one. A summand loses one dimension precisely when its original bound is nonnegative. Thus $r_a=r$ for each representation in Table~\ref{tab:496}. In each representation the scalar dimension is $\sum_{j=0}^{27}(8932-324j-75)=125\,524$.

\begin{table}[H]
\centering\small
\caption{Interpolation for the length-$496$ code}\label{tab:496}
\begin{tabular*}{.95\linewidth}{@{\extracolsep{\fill}}lrrr@{}}
\toprule
Coordinate & Degree & Polynomial coordinates $r_a$ & Scalar conditions\\
\midrule
$x$ & 16 & 448 & $125\,488$\\
One pole at $P_\star$ & 28 & 784 & $125\,488$\\
One pole at $V$ & 26 & 728 & $125\,488$\\
\bottomrule
\end{tabular*}
\par\smallskip
\begin{minipage}{.95\linewidth}
\footnotesize\raggedright
The code is defined over $\F_{32}$. For $(s,\ell,\tau)=(22,27,90)$, each representation has $125\,524$ scalar unknowns before re-encoding. The condition counts exclude auxiliary evaluations.
\end{minipage}
\end{table}

Proposition~\ref{prop:common} uses $11\,239$ auxiliary places for $P_\star$ and $11\,237$ for $V$. The base field supplies only $498$ rational places in total. A degree-four extension satisfies \eqref{eq:places} for either fixed pole. Table~\ref{tab:496} counts coordinates in three representations of the coefficient spaces. These counts do not measure the operations needed to construct or reduce the respective interpolation matrices.

Increasing $s$ to $54$ and $\ell$ to $66$ allows us to take $\tau=93$. With these parameters, $\ell m=21\,384<26\,784=sn$ and
\[
 67(54\cdot403-75)-324\binom{67}{2}-496\binom{55}{2}=105>0.
\]
At the evaluation places, $z_0=y/x^4$ has absolute trace one and $u=1+z_0^8+z_0^2$. The map $z\mapsto z^8+z^2$ on $\F_{32}$ has kernel $\{0,1\}$, since $\gcd(6,31)=1$. Its values have trace zero. As the trace of $1$ is one, the map is injective on the trace-one set and $u$ never vanishes there. Each of the $16$ values of $1/u$ therefore occurs $31$ times on $D$.

Let $S$ consist of any ten of these values. By \eqref{eq:hu},
\[
 f=\prod_{\alpha\in S}(1/u-\alpha),\qquad
 (f)_\infty=310P_\star,\qquad \operatorname{wt}(\ev_D f)=496-310=186 .
\]
In particular $f\in\Lsp(G)$. A word $\rr$ agreeing with $\ev_D f$ on any $93$ positions of its support and zero elsewhere satisfies
\[
 d_H(\rr,0)=d_H(\rr,\ev_D f)=93 .
\]
Thus both $0$ and $\ev_D f$ must occur in $\mathscr L(\rr,93)$.
\end{example}

\subsection{Other Function Fields}\label{sec:other}
We now ask when a projection of bounded degree improves the exponent even if the BN decoder chooses the best available pole. For degree two we control the field of definition of the branch places. In higher degree we exclude total ramification geometrically.

\begin{lemma}\label{lem:simple}
Let $\gamma\geqslant3$. Suppose each geometric branch fiber of a separable degree-$\gamma$ projection contains exactly one ramified place and its index is two. Then the projection is geometrically primitive and \eqref{eq:cs} holds at every geometric place.
\end{lemma}
\begin{proof}
Over the algebraic closure suppose that the map factors through a smooth curve $Y$ with both degrees greater than one. Hurwitz gives a ramification point of $Y\to\mathbb P^1$. If the point has several preimages on $\mathcal X$, each is ramified in the composite. If it has just one preimage, the composite index there is at least four by multiplicativity. Both alternatives violate the hypothesis. Every fiber contains at least $\gamma-1$ places. Apply Proposition~\ref{prop:cs} over the algebraic closure.
\end{proof}

\begin{theorem}\label{th:families}
For each fixed $\gamma\geqslant2$ there are positive-rate families satisfying Theorem~\ref{th:plane} with $q=\Theta_\gamma(n)$ and $g=\Theta_\gamma(n)$. Fix $\lambda>0$ and $a>0$. Take $R=1/2$ for $\gamma=2$ and $R=1/5$ for $\gamma\geqslant3$. Use \eqref{eq:john} with $\Gamma=1$ and $\epsilon=(\log n)^{-\lambda}$ for both decoders, so the common radius is \eqref{eq:familyradius}. For all sufficiently large $n$ the following assertions hold.
\begin{enumerate}
\item Given the equation, the evaluation points and $G$, \rev{the New decoder} computes the first complete list and its messages in expected $\soft(n)$ operations in $\F_q$, including preparation.
\item For every integer $1\leqslant\eta\leqslant(\log n)^a$ and every eligible pole $P$ over $\F_{q^\eta}$, one has $\mu(P)=\Theta_\gamma(g)$. Given the data for the BN decoder specified in Proposition~\ref{prop:common} at such a pole, the online bound \eqref{eq:bncost} gives $\soft(n^\omega)$ operations in $\F_q$ at the same $s,\ell,\tau$.
\end{enumerate}
For each $2\leqslant\eta\leqslant(\log n)^a$, the field $\F_{q^\eta}$ supplies the auxiliary places in Proposition~\ref{prop:common} for every eligible pole. For $\gamma\geqslant3$ the nongap estimate holds at every geometric place.
\end{theorem}
\begin{proof}
For $\gamma=2$, take $q$ odd and let $g=\lfloor q/100\rfloor$ and take a monic irreducible $h(x)$ of degree $2g+2$. The two twists $y^2=\xi h(x)$, for representatives of the square and nonsquare classes, have a total of $2(q+1)$ rational places, counting infinity. Choose a twist with at least $q+1$. The affine equation is smooth and the boundary is $V^2-\xi$ at weight $g+1$. Choose $n=4\lfloor(q-2)/4\rfloor$ affine rational places for $D$ and $G=(n/4)H$. There are at least $q-1$ affine rational places. We have $m=n/2$ and $k=n/2+1-g$ for large $q$.

A finite branch place can become rational only over an extension of degree divisible by $2g+2$. Infinity is unramified. Since $(\log n)^a<2g+2$ for all sufficiently large $n$, every rational place over any of the stated extensions is unramified. By Corollary~\ref{cor:hyp}, $\mu(P)=g+1$ at every such place.

For $\gamma\geqslant3$, fix a prime $p>\gamma$ and let $\kappa$ tend to infinity with $p\nmid\kappa$. Consider
\begin{equation}\label{eq:primitive}
 y^\gamma-\gamma y=\xi x^{\gamma\kappa},\qquad \xi\in\F_q^\times .
\end{equation}
Over the algebraic closure, Eisenstein's criterion in $x$ at $y=0$ gives irreducibility. For $x\ne0$ the $x$-derivative does not vanish. At $x=0$ the roots of $y^\gamma-\gamma y$ are simple. The boundary $V^\gamma-\xi$ is squarefree, so $g=1-\gamma+\kappa\gamma(\gamma-1)/2$. The critical points $y^{\gamma-1}=1$ are simple with distinct nonzero critical values $(1-\gamma)y$. The map $x\mapsto\xi x^{\gamma\kappa}$ is unramified over these values. Thus each branch fiber has exactly one ramified place of index two. Lemma~\ref{lem:simple} and Riemann--Roch imply
\[
 1+g/(\gamma-1)\leqslant\mu(P)\leqslant g+1
\]
at every geometric place.

Choose $q$ to be the least power of $p$ greater than $2000(g+1)$. If $r_0$ is the number of roots of $y^\gamma-\gamma y$ over $\F_q$, each twist has $r_0$ affine places over zero. Each pair with $x\ne0$ and $y^\gamma-\gamma y\ne0$ occurs for exactly one $\xi$. Thus the mean affine count is $r_0+(q-1)(q-r_0)/(q-1)=q$. Choose a twist with at least $q$ affine places. Take $n=300g$ of them for $D$ and $60g$ others as simple poles of $G$. Then $m=60g$ and $k=59g+1$.

We can now choose the decoding parameters for both families, since $m=Rn$ and $k/n$ stays bounded away from zero in each case. As $g/n\leqslant1$, Theorem~\ref{th:johnson} gives \eqref{eq:test} and $\ell m\leqslant sn$ with $s,\ell=O((\log n)^\lambda)$. Both families have $q>4g$. For $\eta\geqslant2$,
\[
 q^\eta+1-2gq^{\eta/2}>\tfrac12 q^\eta\geqslant\tfrac12 q^2.
\]
Since $S_G\leqslant m$, $\mu\leqslant g+1$ and $M_E=O(sn+g)$, the right side of \eqref{eq:places} is $O(n(\log n)^\lambda)=o(q^2)$ uniformly in the pole. In particular a quadratic extension suffices. In Theorem~\ref{th:plane} the finite multiplicities are bounded by one. Thus $\soft(n+g)=\soft(n)$ includes all preparation from the supplied equation, places and divisor. For every eligible pole under consideration, $\mu=\Theta_\gamma(g)=\Theta_\gamma(n)$. Substitution in \eqref{eq:bncost} gives the stated upper bound for the BN decoder. Choosing a twist to construct a family member precedes the input to either decoder.
\end{proof}

In the two families of Theorem~\ref{th:families}, $\ell=O(s)$ and
\[
 \frac{r_a}{\sigma}\leqslant
 \frac{(\ell+1)\gamma}{n\binom{s+1}{2}}
 =O_\gamma\bigl(1/(ns)\bigr).
\]
The extra conditions in Theorem~\ref{th:plane} can only increase the number of scalar constraints. Hence the interpolation step uses the $r_a\leqslant\sigma$ case of Proposition~\ref{prop:interp} for all sufficiently large $n$. The difference in exponents comes from the number of coordinates per coefficient, namely the fixed degree $\gamma$ for \rev{the New decoder} and $\mu(P)=\Theta_\gamma(n)$ for the BN decoder. For either family, even if the one-point decoders choose different admissible positive integers $s,\ell$, each of $B_{\rm BN}$ and $B_{\rm BRS}$ is at least $\mu^{\omega-1}n$. Thus optimizing these expressions over the parameters cannot lower their exponent below $\omega$ on these families. For the common choice in Theorem~\ref{th:families}, \eqref{eq:brsdata} is $O_\gamma(n(\log n)^\lambda)$, so a quadratic extension also supplies enough places for the BRS decoder. This argument bounds the exponents in the formulas only.

For the family in \eqref{eq:primitive}, the fixed choice $(s,\ell)=(2,3)$ gives surplus $1136g-8\tau$. The common guarantee extends to $\tau=142g-1$, beyond the unique decoding radius $120g-1$ given by the designed distance. Already $q>2000(g+1)$ and the selected twist has at least $q$ affine places. Excluding the evaluation points, the support of $G$, the pole and the possible ramification points leaves enough places for Proposition~\ref{prop:common}. Thus the comparison in Theorem~\ref{th:families} also holds at this fixed choice over the base field.

\begin{example}\label{ex:trigonal}
For $y^3-3y=x^{3\kappa}$ over $\F_{1009}$, take $\kappa\in\{1,2,4\}$, $n=72\kappa$, $G=3\kappa H$ and $A=12\kappa H$. Use affine places with $xy\ne0$. For $a\in\F_{1009}^\times$ put $h(a)=\#\{y\in\F_{1009}:y^3-3y=a\}$. Summing $h(x^{3\kappa})$ over $x\in\F_{1009}^\times$ gives $942,912,1008$ such places for $\kappa=1,2,4$, respectively. Here $g=3\kappa-2$ and $(s,\ell)=(1,2)$. The cutoff $\deg A=36\kappa$ gives radius $36\kappa-1$. The sum of the three dimensions in \eqref{eq:coeff} is $72\kappa+9$ by Riemann--Roch. 

With $P=(0,0)$, the function $u=1/y$ has divisor $\kappa H-3\kappa P$. Multiplication by $u^{12-3j}$ identifies the $j$th coefficient space with $\Lsp((36-9j)\kappa P)$. Replacing $r_i$ by $u(P_i)^3r_i$ multiplies each scalar equation by the unit $u(P_i)^{12}$. The function $x^\kappa/y$ has pole divisor $2\kappa P$ since $v_P(x)=1$ and $v_P(y)=3\kappa$. The two representations therefore have $9$ and $6\kappa$ polynomial coordinates. For $\kappa=1,2,4$ the latter counts are $6,12,24$. The scalar spaces are isomorphic for each $\kappa$.
\end{example}

Any separable cubic extension is primitive by primeness of three. Thus exclusion of totally ramified eligible places suffices for \eqref{eq:cs}. For a Kummer equation $y^r=h(x)$ of prime degree $r$ different from the characteristic, places $P$ of the rational subfield with $r\nmid v_P(h)$ are totally ramified \cite[Sec.~3.7]{Sti}. If none of their preimages is eligible in the working fields, Proposition~\ref{prop:cs} applies uniformly. An eligible rational totally ramified place instead gives a single pole of order at most $r$. For composite Kummer degree the intermediate-field hypothesis needs separate attention.

\begin{table}[H]
\centering\small
\caption{Decoding near the designed Johnson radius}\label{tab:families}
\setlength{\tabcolsep}{2pt}
\begin{tabular*}{\linewidth}{@{\extracolsep{\fill}}llllll@{}}
\toprule
Family & Field & Projection & Pole order & \rev{New decoder} & BN decoder\\
\midrule
BBGS & $\F_{q^4}$ & $q_0^{c-1}$ & $q_0^c-q_0^{b+1}+q_0^b$ & $\soft\left(n^{1+\frac{c-1}{2c-1}(\omega-1)}\right)$ & $\soft\left(n^{1+\frac{c}{2c-1}(\omega-1)}\right)$\\
Hyperelliptic & $\F_{q^2}$ & $2$ & $g+1$ & $\soft(n)$ & $\soft(n^\omega)$\\
Equation~\eqref{eq:primitive} & $\F_{q^2}$ & $\gamma\geqslant3$ & $\Theta_\gamma(g)$ & $\soft(n)$ & $\soft(n^\omega)$\\
\bottomrule
\end{tabular*}
\par\smallskip
\begin{minipage}{\linewidth}
\footnotesize\raggedright
The field shown is the working field of the BN decoder. The BBGS row gives online bounds for both decoders, with $P_\star$ fixed for the BN decoder. In the last two rows, $\gamma$ is fixed. The bound for \rev{the New decoder} includes preparation, and the online bound for the BN decoder holds for every eligible pole over the indicated field. In the hyperelliptic family, no ramified place is rational over $\F_{q^2}$. Hence $\mu_{\min}=g+1$ by Corollary~\ref{cor:hyp}.
\end{minipage}
\end{table}

\section{Concluding Remarks}\label{sec:end}

We have presented a complete list decoding algorithm for algebraic geometry codes that uses the full pole divisor of a separable projection. Allowing several poles replaces the least positive nongap $\mu$ at a chosen rational place by the projection degree $\gamma$ in the polynomial representation of each interpolation coefficient. When $\gamma<\mu$, this reduces the rank of the interpolation module from $(\ell+1)\mu$ to $(\ell+1)\gamma$ while preserving the guaranteed decoding radius for the same Guruswami--Sudan parameters.

With the data of Construction~\ref{con:fixed} supplied, the algorithm uses an expected
\[
 \soft\bigl(s^2\ell^{\omega-1}\gamma^{\omega-1}n\bigr)
\]
online operations in $K$. The algorithm accommodates ramified evaluation places and distinct places with the same projection value. We have also shown that precision $s(n-\tau)$ suffices for local root finding and message recovery. Re-encoding on a fixed information set reduces the number of interpolation conditions that depend on the received word from $n\binom{s+1}{2}$ to $(n-k)\binom{s+1}{2}$.

Under the hypotheses of Proposition~\ref{prop:ratio}, the expressions governing the online complexity bounds for our algorithm and the Beelen--Neiger decoder satisfy
\[
 \frac{B_{\mathrm{New}}}{B_{\mathrm{BN}}}
 \leq \left(\frac{\gamma}{\mu}\right)^{\omega-1}.
\]
Thus the ratio tends to zero whenever $\gamma=o(\mu)$. For the BBGS family considered in Section~V, the exponent of $n$ in our online bound is smaller by $(\omega-1)/(2c-1)$ than that in the bound for the BN decoder with the specified pole $P_\star$.

For every fixed projection degree $\gamma\geq 2$, we have constructed positive-rate families for which this improvement persists even when the BN decoder uses an eligible pole with the smallest possible positive nongap. At radii approaching the designed Johnson radius, our algorithm computes the first complete list and recovers the corresponding messages in expected $\soft(n)$ operations, including preparation from the supplied equation, evaluation points and message divisor. For the same decoding parameters, the online bound for the BN decoder has exponent $\omega$ for every eligible pole over the constant field extensions specified in Theorem~\ref{th:families}.

\appendices
\renewcommand{\thetheorem}{\Alph{section}.\arabic{theorem}}
\section{Guaranteed Decoding Radii}\label{app:radius}
We derive the finite-parameter test and give two choices of parameters for the classical Guruswami--Sudan decoder. Throughout, $R$ bounds $m/n$, which can differ from the rate $k/n$.

\subsection{Finite Parameters}
The strict inequality in the dimension count fixes the rounding of the guaranteed radius.

\begin{proposition}\label{prop:finite}
Put
\begin{equation}\label{eq:cut}
 B_{s,\ell}=n-\frac{n(s+1)}{2(\ell+1)}-\frac{\ell m}{2s}-\frac gs .
\end{equation}
The count \eqref{eq:test} holds exactly for integers $0\leqslant\tau<B_{s,\ell}$ in the decoding range. If $B_{s,\ell}>0$, the largest guaranteed integer radius from the count is $\lceil B_{s,\ell}\rceil-1$.
\end{proposition}
\begin{proof}
For $0\leqslant j\leqslant\ell$, Riemann--Roch gives
$\dim\Lsp_K(A-jG)\geqslant\deg A-jm+1-g=N-jm-g$,
also when the right side is negative. Summation gives
\[
 \sum_{j=0}^{\ell}\dim\Lsp_K(A-jG)
 \geqslant(\ell+1)(N-g)-m\binom{\ell+1}{2}.
\]
At each $P_i$ the $b$th condition in \eqref{eq:jet} imposes at most $s-b$ scalar equations. The total is at most $n\binom{s+1}{2}$. Strict excess guarantees a nonzero kernel without assuming independence of the equations. Substituting $N=s(n-\tau)$ and dividing by $s(\ell+1)$ gives \eqref{eq:cut}. If $B_{s,\ell}$ is an integer it must be decreased by one. Otherwise its floor is admissible.
\end{proof}

\subsection{Near the Johnson Radius}
The designed Johnson radius is $n-\sqrt{nm}$. We make the dependence on the gap to a target agreement fraction explicit.

\begin{theorem}\label{th:johnson}
Assume $m/n\leqslant R<1$, $R>0$ and $g/n\leqslant\Gamma$, with $\Gamma\geqslant0$. For $0<\epsilon<1-\sqrt R$ take
\begin{equation}\label{eq:john}
 s=\left\lceil\frac{\Gamma+2}{\epsilon}\right\rceil,\quad
 \ell=\left\lceil\frac{s}{\sqrt R}\right\rceil,\quad
 \tau_\epsilon=\lfloor n(1-\sqrt R-\epsilon)\rfloor .
\end{equation}
Then \eqref{eq:test} and $\ell m\leqslant sn$ hold. With the data of Theorem~\ref{th:main} the expected online cost through $\tau_\epsilon$ is
\begin{equation}\label{eq:johncost}
 \soft_{R,\Gamma}\left(n\gamma^{\omega-1}\epsilon^{-(\omega+1)}\right).
\end{equation}
\end{theorem}
\begin{proof}
Put $z=\sqrt R$. From $s/z\leqslant\ell\leqslant s/z+1$ we obtain
\[
 \frac{s+1}{2(\ell+1)}+\frac{\ell m}{2sn}+\frac{g}{sn}
 \leqslant z+\frac{\Gamma+(z+R)/2}{s}
 < z+\epsilon
 \leqslant 1-\frac{\tau_\epsilon}{n}.
\]
The strict inequality follows from $(z+R)/2<1$ and $s\geqslant(\Gamma+2)/\epsilon$. Proposition~\ref{prop:finite} gives \eqref{eq:test}. Also
$\ell m/(sn)\leqslant z+R/s<z+\epsilon<1$.
Since $s=O_\Gamma(\epsilon^{-1})$ and $\ell=O_{R,\Gamma}(\epsilon^{-1})$, substitution in \eqref{eq:online} gives \eqref{eq:johncost}.
\end{proof}

For fixed $R,\Gamma$ and $\epsilon=(\log n)^{-\lambda}$ with fixed $\lambda>0$, the factors involving $\epsilon$ are polylogarithmic. In Section~\ref{sec:families}, $m=\lfloor Rn\rfloor$ or $m=Rn$, so $n(1-\sqrt R)$ differs from $n-\sqrt{nm}$ by $O_R(1)$. For a given code and any integer target strictly below $n-\sqrt{nm}$, one can take $R=m/n$ if $m>0$, or a sufficiently small positive $R$ if $m=0$, and then choose $\epsilon$ so that \eqref{eq:john} covers the target. A fixed pair $(s,\ell)$ guarantees only the finite radius in Proposition~\ref{prop:finite} via this count.

\subsection{Half the Designed Distance}
A uniform constant choice of parameters also works when $m/n$ tends to zero.

\begin{theorem}\label{th:half}
Fix $0<R<1$ and $\Gamma\geqslant0$. If $m/n\leqslant R$ and $g/n\leqslant\Gamma$, some integers $s,\ell$ depending only on $R,\Gamma$ satisfy \eqref{eq:test} and $\ell m\leqslant sn$ at
\[
 \tau=\left\lfloor\frac{n-m-1}{2}\right\rfloor .
\]
The list has at most one word. The expected online cost under Theorem~\ref{th:main} is $\soft_{R,\Gamma}(n\gamma^{\omega-1})$.
\end{theorem}
\begin{proof}
Choose $1<L<1/R$ as a function of $R$ and set $\ell=\lceil Ls\rceil$. Put $r_0=m/n$. Since $1-\tau/n\geqslant(1+r_0)/2$,
\begin{align*}
 1-\frac{\tau}{n}-\frac{s+1}{2(\ell+1)}-\frac{\ell m}{2sn}-\frac{g}{sn}
 &\geqslant\frac{1+r_0}{2}-\frac{1}{2L}-\frac{Lr_0}{2}
             -\frac{\Gamma+(r_0+1/L)/2}{s}\\
 &\geqslant\frac{L-1}{2}(1/L-R)-\frac{\Gamma+(R+1/L)/2}{s}.
\end{align*}
The constant term is positive. Choose $s$ large enough that the last line is positive and $LR+R/s\leqslant1$. The first requirement gives \eqref{eq:test} and the second gives $\ell m\leqslant sn$. Neither depends on a positive lower bound for $r_0$. Two distinct words in the ball would be at distance at most $2\tau<n-m$, contradicting the designed distance bound. The cost follows from \eqref{eq:online} at constant $s,\ell$.
\end{proof}

\begingroup
\section{\texorpdfstring{Interpolation in the One-Point Decoders}{Interpolation in the One-Point Decoders}}\label{app:rows}
The initial interpolation in the BN decoder needs a function $R$ of bounded pole order. The alternative generators of the BRS decoder involve further calls to \textsc{Interpolate} to reconstruct products. We first show why line~7 of \cite[Algorithm~2]{BRS} needs attention, then verify the choice of shift for these additional calls.

\subsection{\texorpdfstring{A Counterexample to the Literal Row Selection}{A Counterexample to the Literal Row Selection}}
\begin{example}\label{ex:row}
Over $\F_5$ consider the elliptic curve
\[
 Y^2=X^3-X+1
\]
with $P_\infty$ the point at infinity. The discriminant is nonzero since $4(-1)^3+27=23\ne0$ in $\F_5$. The pole orders of $X,Y$ are $2,3$, respectively. Thus $\mu=2$ and $(1,Y)$ is an Ap\'ery basis for $G=0$. Let $D$ consist of the six points with $X\in\{0,1,-1\}$ and $Y\in\{1,-1\}$. Take
\[
 (s,\ell,\tau)=(1,1,1),\qquad r_i=2X(P_i)^2Y(P_i),\qquad h=X^3-X .
\]
The two sides of \eqref{eq:test} are $8$ and $6$. The function $X$ is a local parameter at $(0,1)$. Over $K=\F_{125}$, the Hasse--Weil lower bound $126-2\sqrt{125}>103$ supplies more than enough places outside $D$ and $P_\infty$ for $M_E=11$ and \eqref{eq:brsdata}. We may use $X$ for both projections.

For a row $(a,b,c)$ over $K[X]$, the equations $a+bY=cr_i$ at the two points over each abscissa are equivalent to
\[
 a\equiv0\pmod h,\qquad b\equiv2X^2c\pmod h.
\]
Indeed, addition and subtraction separate the two signs of $Y$. With the shift $-\mat d=(-4,-5/2,-1)$ of line~5 of \cite[Algorithm~2]{BRS}, the Popov basis of these relations is
\[
 \mat P=\begin{pmatrix}
 h&0&0\\
 0&X^2&1/2\\
 0&2X&X
 \end{pmatrix}.
\]
Every row satisfies the congruences. The map $(a,b,c)\mapsto(a,b-2X^2c)\bmod h$ is onto $(K[X]/(h))^2$. Its kernel has codimension six, equal to $\deg\det\mat P$ since $\det\mat P=h^2$. The rows therefore span the kernel. Their shifted degrees are $-1,-1/2,0$ with respective pivots in columns $1,2,3$. Each pivot is monic and the other entries in its column have lower degree.

The last column is $(0,1/2,X)^{\mathsf T}$. No row has last entry $1$. Dividing the second row by $1/2$ as in Proposition~\ref{prop:common} gives $R=2X^2Y$ with pole order $7=n+2g-1-m$. The example concerns the selection of a row from the computed basis. The interpolation problem has a solution.
\end{example}

\subsection{\texorpdfstring{Minimum Pole Order for Product Interpolation}{Minimum Pole Order for Product Interpolation}}
For the BRS decoder column in Table~\ref{tab:cost}, use the shift of \cite[Lemma~V.11]{BRS} in every call to \textsc{Interpolate}. For a divisor $A'$ and $M'$ distinct finite rational places disjoint from its support, let $y_i^{(A')}$ be the Ap\'ery elements. For $\mat a=(a_i)_{i<\mu}$ put $f_{\mat a}=\sum_i a_i(X)y_i^{(A')}$. Use the relation module of Section~\ref{sec:common} with these places and prescribed values in place of $D$ and $\rr$. Its shift is $-\mat d$ with
\[
 d_i=\frac{M'+2g-\deg A'-\delta_{A'}(y_i^{(A')})}{\mu}
 \quad (0\leqslant i<\mu),\qquad d_\mu=0 .
\]

\begin{lemma}\label{lem:mininterp}
The last pivot row has the form $(\mat a,1)$. The function $f_{\mat a}$ interpolates the prescribed values and minimizes $\delta_{A'}$ among all interpolating functions in $\bigcup_{v\in\mathbb Z}\Lsp_K(A'+vP_\infty)$. In particular $\deg a_i<d_i$ for $i<\mu$.
\end{lemma}
\begin{proof}
The Riemann--Roch argument of Proposition~\ref{prop:common}, with $n,G$ replaced by $M',A'$, yields a row $(\mat b,1)$ with $\deg b_i<d_i$. Its shifted degree is zero and its pivot is last. In an expansion in Popov basis rows, the largest pivot among terms attaining the maximum shifted degree is the pivot of the sum, by the proof of \eqref{eq:predict}. Hence the last pivot row has shifted degree at most zero. Its last entry is nonzero, monic and of degree at most zero, hence equals $1$. All other rows have zero last entry and generate the relations with last entry zero.

Suppose a solution $(\mat b,1)$ has $\delta_{A'}(f_{\mat b})<\delta_{A'}(f_{\mat a})$. Since
\[
 \delta_{A'}(f_{\mat a})
 =M'+2g-\deg A'+\mu\max_{i<\mu}(\deg a_i-d_i),
\]
the pivot $j$ of $(\mat a-\mat b,0)$ satisfies $\deg(a_j-b_j)=\deg a_j$. The latter degree is strictly smaller than the pivot degree in column $j$ by column reduction of the last row. Yet a relation with pivot $j$ has degree in that column at least the pivot degree, by the same largest-pivot argument. This contradiction proves minimality. The strict coordinate bounds now follow by comparison with the Riemann--Roch solution.
\end{proof}

\subsection{\texorpdfstring{The Alternative Generators and Their Cost}{The Alternative Generators and Their Cost}}
For $0\leqslant u\leqslant\ell$ put $G_u=-(s-u)_+D-uG$ and $k_u=\min(u,s)$. For $g\geqslant1$ let $g_v^{(u)}$, $v=1,2$, be the generators from \cite[Corollary~IV.5]{BRS}. For $g=0$ take the pair specified below. In either case we use
\[
 z^{u-k_u}(z-R)^{k_u}g_v^{(u)}
 \qquad(0\leqslant u\leqslant\ell,\ v=1,2)
\]
from \cite[Remark~IV.7]{BRS}. Here $R$ is obtained by Lemma~\ref{lem:mininterp} on $D$ for $G$. In particular $\delta_G(R)\leqslant n+2g-1-m$. For $u-k_u\leqslant j\leqslant u$, a nonzero $z^j$-coefficient $b_{u,j,v}$ is a scalar multiple of $(-R)^{u-j}g_v^{(u)}$. Put $h_u=\max(0,s-u+1)$. Suppose first that $g\geqslant1$. The estimate in \cite[Corollary~IV.5]{BRS} gives
\[
 \delta_{G_u}(g_v^{(u)})\leqslant4g-2+(u+1)m+h_u n .
\]
Since $P_\infty$ lies outside $D$ and $u-j+h_u\leqslant s+1$, we have
\[
 \begin{aligned}
 \Delta&:=\delta_{-jG}(b_{u,j,v})-jm\\
 &\leqslant (u-j)(n+2g-1-m)+4g-2+(u+1)m+h_u n-jm\\
 &\leqslant m+(u-j+2)(2g-1)+(s+1)n .
 \end{aligned}
\]

The first term in the maximum in \eqref{eq:brsdata} gives $\Delta+2g+\mu\leqslant M_{\rm BRS}$, using $u-j\leqslant\ell$. 

When $g=0$, we have $\mu=1$ and the field is $K(X)$. The module for $G_u$ is the principal ideal in $K[X]$ generated by the product of the monic irreducibles for the finite places of $-G_u$, with their prescribed multiplicities. Use this generator twice. Its pole order is $um+(s-u)_+n$, so
\[
 \Delta\leqslant(u-j)(n-1)+(s-u)_+n\leqslant sn.
\]
Thus $\Delta+1\leqslant M_{\rm BRS}$ by the second term.

In both cases $\Delta<M_{\rm BRS}$ even when $m<2g-1$. By Lemma~\ref{lem:mininterp}, interpolation from the auxiliary evaluations with divisor $-jG$ returns a function of order at most $\delta_{-jG}(b_{u,j,v})$. Its difference from the required coefficient belongs to a Riemann--Roch space of degree $\Delta-M_{\rm BRS}<0$, so the coefficient is recovered exactly. The stronger inequality with $2g+\mu$ is the input bound for the basis products in \cite[Sec.~V-D]{BRS}. Zero coefficients may be returned directly.

There are $O(s\ell)$ coefficient positions. Since $M_{\rm BRS}=O(\ell(n+g))$, interpolation and basis products together cost $\soft(s\ell^2\mu^{\omega-1}(n+g))$ by \cite[Proposition~V.12 and Remarks~V.16 and~V.24]{BRS}. Setting $d_\mu=0$ changes the shift by one in a single entry and leaves this bound unchanged. Indeed, the relation data have the same dimensions and the shift magnitudes remain $O(1+(M'+g)/\mu)$ by \cite[Lemma~III.3]{BRS}.

Finally $\Delta=O(s(n+g))$ since $u-j\leqslant s$. Multiplication by an Ap\'ery element for the zero divisor adds at most $2g-1+\mu$ to the pole order. Each Ap\'ery element for $-jG$ has order at least $jm$ relative to $-jG$. Hence the generator matrix has polynomial degree $O(s(n+g)/\mu)$ and $2(\ell+1)\mu$ rows and $(\ell+1)\mu$ columns. Basis extraction and shifted reduction as in \cite[Corollary~II.11 and Remark~V.26]{BRS} cost
\[
 \soft\bigl((\ell\mu)^\omega(1+s(n+g)/\mu)\bigr)
 =\soft\bigl(s\ell^\omega\mu^{\omega-1}(n+g)\bigr),
\]
where $\mu\leqslant g+1\leqslant n+g$. This absorbs the cost of coefficient recovery and gives the first bound in Section~\ref{sec:intro} for the specified version of the BRS decoder.
\par\endgroup

\section*{Acknowledgment}
OpenAI ChatGPT 6.2-Astra and 6.3-Astra contribution to the proofs included the constant relation in Proposition~\ref{prop:interp}, the row normalization in Proposition~\ref{prop:common}, the example and interpolation arguments in Appendix~\ref{app:rows}, and both proofs of Lemma~\ref{lem:bbgspole}. The authors are responsible for the results and statements in the article.


\begin{thebibliography}{28}

\bibitem{GS}
V.~Guruswami and M.~Sudan, ``Improved decoding of {Reed--Solomon} and
  algebraic-geometry codes,'' \emph{IEEE Transactions on Information Theory},
  vol.~45, no.~6, pp. 1757--1767, 1999.

\bibitem{Sudan}
M.~Sudan, ``Decoding of {Reed Solomon} codes beyond the error-correction bound,'' \emph{Journal of Complexity}, vol.~13, no.~1, pp.~180--193, 1997.

\bibitem{SW}
M.~A. Shokrollahi and H.~Wasserman, ``List decoding of algebraic-geometric codes,'' \emph{IEEE Transactions on Information Theory}, vol.~45, no.~2, pp.~432--437, 1999.

\bibitem{OS}
V.~Olshevsky and M.~A. Shokrollahi, ``A displacement approach to efficient decoding of algebraic-geometric codes,'' in \emph{Proceedings of the 31st Annual ACM Symposium on Theory of Computing}, 1999, pp.~235--244.

\bibitem{HN}
T.~H{\o}holdt and R.~R. Nielsen, ``Decoding {Hermitian} codes with {Sudan}'s algorithm,'' in \emph{Applied Algebra, Algebraic Algorithms and Error-Correcting Codes}, ser. Lecture Notes in Computer Science, vol.~1719. Berlin, Germany: Springer, 1999, pp.~260--270.

\bibitem{AP}
D.~Augot and L.~Pecquet, ``A {Hensel} lifting to replace factorization in list-decoding of algebraic-geometric and {Reed--Solomon} codes,'' \emph{IEEE Transactions on Information Theory}, vol.~46, no.~7, pp.~2605--2614, 2000.

\bibitem{LO}
K.~Lee and M.~E. O'Sullivan, ``List decoding of {Hermitian} codes using {Gr\"obner} bases,'' \emph{Journal of Symbolic Computation}, vol.~44, no.~12, pp.~1662--1675, 2009.

\bibitem{BB}
P.~Beelen and K.~Brander, ``Efficient list decoding of a class of algebraic-geometry codes,'' \emph{Advances in Mathematics of Communications}, vol.~4, no.~4, pp.~485--518, 2010.

\bibitem{MRG}
R.~Matsumoto, D.~Ruano, and O.~Geil, ``Generalization of the {Lee--O'Sullivan} list decoding for one-point {AG} codes,'' \emph{Journal of Symbolic Computation}, vol.~55, pp.~1--9, 2013.

\bibitem{NB}
J.~S.~R. Nielsen and P.~Beelen, ``Sub-quadratic decoding of one-point
  {Hermitian} codes,'' \emph{IEEE Transactions on Information Theory}, vol.~61,
  no.~6, pp. 3225--3240, 2015.

\bibitem{WCZ}
Y.~Wan, L.~Chen, and F.~Zhang, ``{Guruswami--Sudan} decoding of elliptic codes through module basis reduction,'' \emph{IEEE Transactions on Information Theory}, vol.~67, no.~11, pp.~7197--7209, 2021.

\bibitem{BRS}
P.~Beelen, J.~Rosenkilde, and G.~Solomatov, ``Fast decoding of {AG} codes,''
  \emph{IEEE Transactions on Information Theory}, vol.~68, no.~11, pp.
  7215--7232, 2022.

\bibitem{BN}
P.~Beelen and V.~Neiger, ``Faster list decoding of {AG} codes,'' \emph{IEEE
  Transactions on Information Theory}, vol.~71, no.~5, pp. 3397--3408, 2025.

\bibitem{BM}
P.~Beelen and M.~Montanucci, ``List-decoding of {AG} codes without genus
  penalty,'' \emph{IEEE Transactions on Information Theory}, vol.~71, no.~2,
  pp. 871--880, 2025.

\bibitem{ChaseH}
J.~Liang, J.~Zhao, and L.~Chen, ``Low-complexity {Chase} decoding of {Hermitian} codes with improved interpolation and root-finding,'' \emph{IEEE Transactions on Communications}, vol.~73, no.~8, pp.~5509--5522, 2025.

\bibitem{ChaseE}
Y.~Wan, J.~Liang, L.~Chen, and F.~Zhang, ``Low-complexity {Chase} decoding of elliptic codes,'' \emph{IEEE Transactions on Communications}, vol.~73, no.~10, pp.~8574--8586, 2025.

\bibitem{Li}
M.~Li, ``Error sensitive decoding of AG codes,'' preprint, \href{https://arxiv.org/abs/2612.03143v1}{arXiv:2612.03143v1}, 2026.

\bibitem{GSrep}
V.~Guruswami and M.~Sudan, ``On representations of algebraic-geometry codes,'' \emph{IEEE Transactions on Information Theory}, vol.~47, no.~4, pp.~1610--1613, 2001.

\bibitem{Pel}
R.~Pellikaan, ``On the gonality of curves, abundant codes and decoding,'' in \emph{Coding Theory and Algebraic Geometry}, ser. Lecture Notes in Mathematics, H.~Stichtenoth and M.~A. Tsfasman, Eds., vol.~1518. Berlin, Germany: Springer, 1992, pp.~132--144.

\bibitem{Sti}
H.~Stichtenoth, \emph{Algebraic Function Fields and Codes}, 2nd~ed., ser.
  Graduate Texts in Mathematics.\hskip 1em plus 0.5em minus 0.4em\relax Berlin,
  Germany: Springer, 2009, vol. 254.

\bibitem{JNSV}
C.-P. Jeannerod, V.~Neiger, {\'E}.~Schost, and G.~Villard, ``Fast computation
  of minimal interpolation bases in {Popov} form for arbitrary shifts,'' in
  \emph{Proceedings of the 2016 ACM International Symposium on Symbolic and
  Algebraic Computation}, 2016, pp. 295--302.

\bibitem{NRS}
V.~Neiger, J.~Rosenkilde, and {\'E}.~Schost, ``Fast computation of the roots of
  polynomials over the ring of power series,'' in \emph{Proceedings of the 2017
  ACM International Symposium on Symbolic and Algebraic Computation}, 2017, pp.
  349--356.

\bibitem{Hess}
F.~Hess, ``Computing Riemann--Roch spaces in algebraic function fields and related topics,'' \emph{Journal of Symbolic Computation}, vol.~33, no.~4, pp.~425--445, 2002.

\bibitem{DW}
D.~Darkaoui and M.~Weimann, ``Fast computation of Riemann--Roch spaces for singular curves,'' preprint, \href{https://arxiv.org/abs/2603.00672v1}{arXiv:2603.00672v1}, 2026.

\bibitem{JNSV17}
C.-P. Jeannerod, V.~Neiger, {\'E}.~Schost, and G.~Villard, ``Computing
  minimal interpolation bases,'' \emph{Journal of Symbolic Computation},
  vol.~83, pp.~272--314, 2017.

\bibitem{MCA}
J.~{von zur Gathen} and J.~Gerhard, \emph{Modern Computer Algebra},
  3rd~ed.\hskip 1em plus 0.5em minus 0.4em\relax Cambridge, U.K.: Cambridge
  University Press, 2013.

\bibitem{BBGS}
A.~Bassa, P.~Beelen, A.~Garcia, and H.~Stichtenoth, ``Towers of function fields
  over non-prime finite fields,'' \emph{Moscow Mathematical Journal}, vol.~15,
  no.~1, pp. 1--29, 2015.

\bibitem{Hu}
C.~Hu, ``Explicit construction of {AG} codes from a curve in the tower of
  {Bassa--Beelen--Garcia--Stichtenoth},'' \emph{IEEE Transactions on
  Information Theory}, vol.~63, no.~11, pp. 7237--7246, 2017.
  Preprint version, \href{https://arxiv.org/abs/1507.03418v1}{arXiv:1507.03418v1}, 2015.

\end{thebibliography}
\end{document}